%% file: CameraReady2027.tex
\documentclass[letterpaper]{article} 
\usepackage[ccby]{aaai2027}  
\usepackage[hyphens]{url}  
\usepackage{graphicx} 
\usepackage{natbib}  
\usepackage{caption} 
\usepackage{algorithm}
\usepackage{algorithmic}
\usepackage{comment}
\usepackage{enumitem}

\usepackage{newfloat}
\usepackage{listings}
\DeclareCaptionStyle{ruled}{labelfont=normalfont,labelsep=colon,strut=off} 
\floatstyle{ruled}
\newfloat{listing}{tb}{lst}{}
\floatname{listing}{Listing}
\usepackage{amsmath}
\usepackage{amsfonts}
\usepackage{amsthm}
\usepackage[noabbrev,capitalise,nameinlink]{cleveref}
\usepackage{tikz}

\newtheorem{theorem}{Theorem}

\newtheorem{definition}{Definition}
\newtheorem{example}{Example}

\newtheorem{proposition}{Proposition}
\newtheorem{remark}{Remark}

\usepackage{subcaption}

\def\Nat{\mathbb{N}}
\def\Real{\mathbb{R}}

\DeclareMathOperator{\Expect}{\mathsf{E}}
\newcommand{\ind}[1]{
    \mathbf{1}\{ {#1} \}
}

\newcommand{\abr}[1]{\langle {#1} \rangle }
\def\Prob{{\sf P}}

\newcommand{\mc}[1]{\Phi_{#1} }

\usepackage{booktabs}

\title{Path-Complete Supermartingale Certificates}
\author{
    Alessandro Abate\textsuperscript{\rm 1},
    Virginie Debauche\textsuperscript{\rm 1}\corresponding,
    Mirco Giacobbe\textsuperscript{\rm 2,\rm 3},
    Diptarko Roy\thanks{This work was carried out while the author was affiliated with the School of Computer Science, University of Birmingham, United Kingdom.}\textsuperscript{\rm 3}\corresponding
}
\affiliations {
    \textsuperscript{\rm 1} Department of Computer Science, University of Oxford, Oxford, United Kingdom\\
    \textsuperscript{\rm 2} School of Computer Science, University of Birmingham, United Kingdom\\
    \textsuperscript{\rm 3} Zeroth Research, Birmingham, United Kingdom\\
    $\{$alessandro.abate, virginie.debauche$\}$@cs.ox.ac.uk, m.giacobbe@bham.ac.uk, diptarko.roy@zeroth.org
}

\begin{document}

\maketitle

\begin{abstract}
Supermartingale certificates provide mathematically rigorous guarantees that a stochastic process satisfies a formal specification of its intended behaviour within a desired probability bound. However, for systems with varying parameter configurations, or subject to adversarial switching between operating modes or to arbitrary exogenous inputs, existing techniques--which rely on a single common certificate across all modes--yield overly conservative probability bounds. In this paper, we consider reach-avoidance specifications of discrete-time stochastic systems under arbitrary switching. We establish a new proof rule that augments the supermartingale certificate with memory of the switching sequence using a path-complete framework. Moreover, we derive tractable conditions for synthesising quadratic certificates. We demonstrate the proposed methodology through numerical examples: our method yields tighter probability bounds while preserving guarantees under arbitrary switching, highlighting the conservatism of common certificates and the benefits of our path-complete approach.
\end{abstract}

\section{Introduction}

Safety-critical systems are routinely subject to random disturbances and naturally modelled as discrete-time stochastic processes over continuous state spaces \cite{kushner1965stability}. A central verification question is whether such a system satisfies a formal specification, such as reaching a target set, avoiding an unsafe set, or combining of the two (reach-avoidance). A classic technique builds upon martingale theory: the convergence and large-deviation properties of supermartingale processes yield bounds on the probability of reaching or avoiding given sets of states \cite[Chapter 4]{douc2018markov}. Such proof rules, known as supermartingale certificates, have been successfully applied to the verification of stochastic dynamical systems and probabilistic programs \cite{DBLP:conf/cav/ChakarovS13,DBLP:conf/tacas/ChatterjeeHLZ23}.

In many applications, however, the stochastic model is itself uncertain. The dynamics may depend on time-varying parameter configurations \cite{DBLP:conf/nips/LecarpentierR19,pmlr-vR3-choi01a,DBLP:conf/nips/Abbasi-YadkoriBKSS13}, be learned from data with limited statistical accuracy \cite{DBLP:journals/ejcon/LuppiBPT24,ben2005control,DBLP:conf/nips/TaskesenIK023}, or be subject to unpredictable and uncontrollable exogenous inputs \cite{GBLLM_2025}. Formalisms capturing uncertain transition probabilities include interval Markov decision processes and convex ambiguity sets \cite{DBLP:conf/qest/HahnHHLT17,DBLP:journals/mp/EsfahaniK18}. In this work, we consider \emph{switching stochastic systems}: finite collections of probability kernels over a common state space, in which a switching signal selects the active kernel at each time step. Treating the switching signal as an arbitrary exogenous input yields a worst-case model with two layers of uncertainty: the intrinsic stochasticity of the state evolution within each mode, and the adversarial, time-dependent selection of the mode itself.

Supermartingale certificates extend to nondeterministic settings by requiring a single function to satisfy the per-step inequality under every resolution of the nondeterminism \cite{DBLP:conf/cav/ChakarovS13,DBLP:conf/cav/ChatterjeeGMZ22}. Such a \emph{common} certificate, analogous to common Lyapunov functions \cite{AJPR:14}, proves robustness against state-feedback adversaries, making it overly conservative under arbitrary switching. Concretely, we exhibit a simple system that almost surely reaches its target under every switching signal, yet provably admits no common certificate (\cref{fig:example-no-common-certificate}). To overcome this limitation, we extend the \emph{path-complete framework}--introduced for the stability analysis of deterministic switching systems \cite{AJPR:14} and since applied to feedback stabilisation \cite{DelAlvJunJun24} and safety verification \cite{Anand2026Automatica}--to supermartingale certificates. A path-complete certificate comprises finitely many functions, indexed by the nodes of a labelled graph whose edges encode mode-wise inequalities.

Our contribution is threefold. First, we develop the theory of path-complete supermartingale certificates, the first tailored to open-loop adversarial switching: path-complete ranking supermartingales certify almost-sure reachability with a uniform bound on the expected hitting time (\cref{thm:pcrs-proves-as-reach}), while path-complete reach-avoid supermartingales yield lower bounds on reach-avoid probabilities (\cref{thm:graph-reach-avoid-sound}). We show that path-complete certificates are strictly more expressive than common ones, irrespective of their functional form. Second, we derive tractable synthesis conditions by reducing the certificate conditions to linear matrix inequalities under quadratic certificates. Third, we evaluate the framework on stochastic switched systems with linear dynamics (\cref{ex:no-common-but-exists-orderZero,ex:switched-2d-cocomplete}), illustrating the gain in expressive power yielded by path-complete certificates.
\\[-0.2cm]

\noindent \textbf{Notation:} $\Nat$ and $\Nat_{\geq k}$ denotes the sets of natural numbers and natural numbers greater or equal to $k$, respectively. For $M \in \Nat_{\geq 1}$, let $\langle M \rangle :=\{1, \dots, M\}$. 

\section{Preliminaries}

This section reviews the preliminaries on switching stochastic systems and the path-complete formalism.

\subsection{Switching stochastic systems}

We focus on \emph{switching stochastic systems}, consisting of finite collections of probability kernels over a common state space. 

\begin{definition}[Switching Stochastic System]
Let $\mu$ be an initial distribution on a state space $(X,\Sigma)$.
Suppose $M \in \Nat_{\geq 1}$ and $F = \{ P_m : m \in \abr{M} \} $ is a set of probability kernels, $P_m : X \times \Sigma \to [0, 1]$ for each $m \in \abr{M}$. We say that $F$ is a \emph{switching stochastic system} with initial distribution $\mu$.
\end{definition}

\noindent A \emph{switching signal} $\sigma : \Nat \to \abr{M}$ determines the active transition kernel at each time step. Together with the initial distribution $\mu$, the switching signal induces a time-inhomogeneous Markov chain whose transition kernel at time $k \in \Nat$ is given by $P_{\sigma(k)}$. Equivalently, it defines a probability measure $\Prob_{\mu}^\sigma : \mathcal{F} \to [0,1]$ over the filtered sequence space $(X^\Nat, \mathcal{F}, \{ \mathcal{F}_k \colon k \in \Nat \})$ \cite[Theorem 49]{Pollard_2001}. This defines a sequence of random variables $\{ \mc{k} : k \in \Nat \}$ where the distribution of $\Phi_0$ is $\mu$ and the distribution of $\mc{k+1}$ given $\mc{k}$ is given by $P_{\sigma(k)}$, \textit{i.e.},
\begin{equation}\label{eqn:markov-prop}
    \Prob_{\mu}^{\sigma} (\Phi_{k+1} \in A \mid \mathcal{F}_k) ~=~ P_{\sigma(k)}(\Phi_k, A)
\end{equation}
for every $A \in \Sigma$, and every $k \in \Nat$.
To express this in terms of expectations, we use the following notation. For a
measurable function $f : X \to \Real_{\geq 0}$, let
\[
    P_{\sigma(k)}[f](x) \;:=\; \int_X f(y)\, P_{\sigma(k)}(x, \mathrm{d}y)
\]
denote the expected value of $f$ at time $k+1$, given that the state at time $k$
is $x$, and let
$
    \mu f \;:=\; \int_X f(x)\, \mu(\mathrm{d}x)
$
denote the expected value of $f$ at the initial time. The property \eqref{eqn:markov-prop}
is then equivalent to requiring that, for every measurable
$f : X \to \Real_{\geq 0}$,
\begin{align}\label{eqn:post-exp-kernel}
    {\sf E}_\mu^\sigma\big(f(\Phi_{k+1}) \mid \mathcal{F}_k\big)
      \;=\; P_{\sigma(k)}[f](\Phi_k)
    \quad \Prob_\mu^\sigma\text{-a.s.}
\end{align}

Throughout this work, we consider \emph{arbitrary switching}, meaning that no assumptions are imposed on the switching signal. In particular, the switching signal is viewed as an arbitrary exogenous input or disturbance: hence, all the ensuing results are established in the worst-case setting. This modelling framework captures two distinct sources of uncertainty: the intrinsic stochasticity of the state evolution through the probability kernels, and the uncertainty in the operating mode resulting from the switching signal. Such a model naturally arises in systems with uncertain parameter configurations and with adversarial switching, for instance.

Switching stochastic systems can equivalently be viewed as Markov decision processes (MDPs) with a measurable state space and a finite action space, where each action corresponds to a probability kernel. This viewpoint encompasses both finite- and continuous-state systems. The distinction lies in the interpretation of the actions. In the MDP framework, actions are selected by a policy, which may depend on the current state (or more generally on the history), to optimise a performance criterion. In contrast, the switching signal in a switching stochastic system is an exogenous time-dependent input that is independent of the current state trajectory. From the MDP perspective,  arbitrary switching thus corresponds to considering open-loop adversarial action sequences rather than policy-based ones.

The kernel-based formulation adopted in this work encompasses a broad range of switching stochastic systems.

\begin{example}[Switching linear systems with additive noise]

Consider the dynamics
\[
x_{k+1}~=~A_{\sigma(k)}x_k+w_k,
\]
where $\sigma:\Nat\to\langle M\rangle$ is the switching signal, $\{A_m\}_{m\in\abr{M}}$ is a finite collection of matrices and $\{w_k\}_{k\in\Nat}$ is a collection of  i.i.d.\ random variables, each having distribution $\Delta$. Such a system naturally induces a switching stochastic system by associating to each mode $m\in\abr{M}$ the probability kernel
\[
P_m(x,B) ~:=~ \Delta(\{ w \in \Real^d \colon  A_m x + w \in B \}),
\]
cf.\ \cite[Section 2.1.1]{douc2018markov}
\hfill $\triangle$
\end{example}

\begin{example}[Random linear dynamics] \label{Exmp:RandomLinearDynamics}

Consider a switching system in which, for each mode $m \in \langle M \rangle$, the successor state is given by 
\[ x_{k+1}=A_{m,i}x_k ~\text{ with probability }~ p_{m,i}, \] 
where $\sum_{i=1}^K p_{m,i}=1$. This is a particular instance of a switching stochastic system, with probability kernels 
    \[ 
    P_m(x,B) ~:=~\sum_{i=1}^K p_{m,i} ~\ind{A_{m,i} x \in B}, 
    \]
 cf.\ \cite[Simple Bilinear Model]
 {meyn_tweedie_glynn_2009}.
\hfill $\triangle$
\end{example}

\begin{figure}[t!]
    \centering
    \begin{subfigure}{0.48\linewidth}
    \centering
\begin{tikzpicture}[
      >=stealth,
      shorten >=1pt,
      state/.style={circle, draw, inner sep=1.5pt, minimum size=6.5mm},
      prob/.style={inner sep=2pt}
    ]
    \begin{scope}
      \node[state] (l1) at (0, 0)    {$x_1$};
      \node[state] (l2) at (2, 0)    {$x_2$};
      \node[state] (l0) at (1, -1.6) {$x_0$};   
      \path[->]
        (l1) edge[loop left] node[prob] {$\tfrac{1}{2}$} ()
        (l1) edge             node[prob, above] {$\tfrac{1}{2}$} (l2)
        (l2) edge             node[prob, right=1pt] {$1$} (l0)
        (l0) edge[loop left] node[prob] {$1$} ();
    \end{scope}
    \end{tikzpicture}
    \caption{$P_1$.}
    \end{subfigure} \hfill
     \begin{subfigure}{0.48\linewidth}
    \centering
\begin{tikzpicture}[
      >=stealth,
      shorten >=1pt,
      state/.style={circle, draw, inner sep=1.5pt, minimum size=6.5mm},
      prob/.style={inner sep=2pt}
    ]
    \begin{scope}[xshift=4.4cm]
      \node[state] (r1) at (0, 0)    {$x_1$};
      \node[state] (r2) at (2, 0)    {$x_2$};
      \node[state] (r0) at (1, -1.6) {$x_0$};   
      \path[->]
        (r2) edge[loop right] node[prob] {$\tfrac{1}{2}$} ()
        (r2) edge             node[prob, above] {$\tfrac{1}{2}$} (r1)
        (r1) edge             node[prob, left=1pt] {$1$} (r0)
        (r0) edge[loop right] node[prob] {$1$} ();
    \end{scope}
  \end{tikzpicture}
  \caption{$P_2$.}
  \end{subfigure}
\caption{A three-state system reaching $x_0$ almost-surely under arbitrary switching, admitting a co-complete graph-based certificate but
no common ranking supermartingale.}
\label{fig:example-no-common-certificate}
\end{figure}
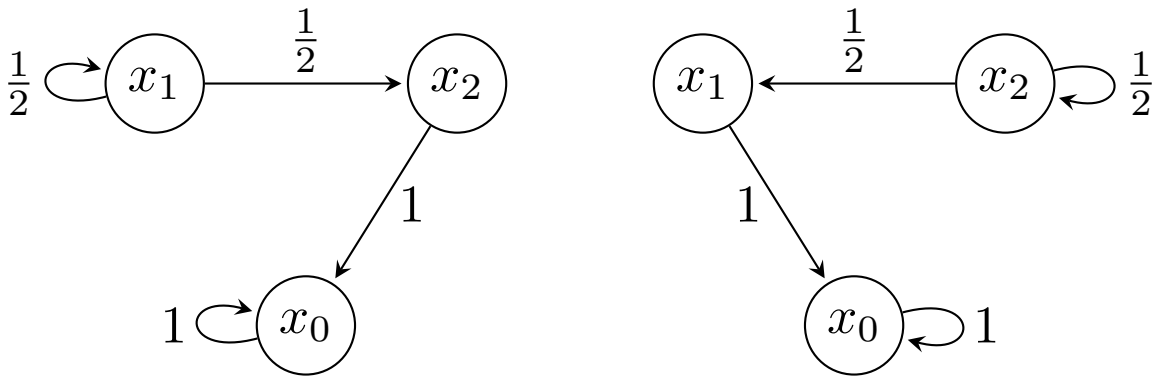

\begin{example}[Finite state space] \label{Exmp:SwitchedMarkovChains}

A third class of switching stochastic systems is obtained by switching between finite-state Markov chains. Let $X := \{x_1,\dots,x_N\}$ and, for each mode $m \in \langle M \rangle$, let $P_m \in [0,1]^{N\times N}$ be a stochastic matrix. If $\mu_k\in[0,1]^N$ denotes the distribution of the state at time $k$, then its evolution is given by
    \[
    \mu_{k+1}~=~\mu_kP_{\sigma(k)}.
    \]
Equivalently, the associated probability kernel is
    \[ 
    P_m(x_i,\{x_j\}) ~:=~ (P_m)_{ij},
    \]
for $i,j\in{1,\dots,N}$. 

As a particular instance of this class, consider the three-state switching stochastic system with $X=\{x_0,x_1,x_2\}$ and two modes, whose probability kernels are illustrated in~\cref{fig:example-no-common-certificate}. Despite its simplicity, this system plays a key role in~\cref{ex:no-common-but-exists-cocomplete}, where we establish that the proposed path-complete framework is strictly less conservative than the common-certificate approach. \hfill $\triangle$
\end{example}

The present framework assumes arbitrary switching but does not encompass \textit{stochastic} switching signals, such as those arising in Markov jump systems: the path-complete framework has been recently extended to this latter  setting in~\cite{DRJ_2022}.

\subsection{Path-complete framework}

The path-complete formalism uses directed and labelled graphs to encode collections of inequalities satisfied by multiple functions. Throughout this manuscript, we consider finite graphs $\mathcal{G}=(S,E)$, where $E\subseteq S\times \langle M\rangle\times S$. Edge labels correspond to the modes of the switching system, while each node is associated with a function linked by the graph-induced inequalities. To certify properties under arbitrary switching, the graph must represent every finite switching sequence, a property known as \emph{path-completeness}.

\begin{definition}[Path-complete graph]\label{Defn}
Given $M \in \Nat_{\geq 1}$, a directed and $M$-labelled graph $\mathcal{G} = (S, E)$ is \emph{path-complete over $\abr{M}$} if for every finite label sequence $(m_0,\dots,m_{K-1})\in \langle M\rangle^K$, $K\in\mathbb{N}_{\geq 1}$, there exists a node sequence $(s_0,\dots,s_{K})\in S^{K+1}$ such that $(s_k,m_k,s_{k+1})\in E$ for all $0\leq k\leq K-1$.
\end{definition}

\noindent Path-completeness guarantees that every switching sequence corresponds to a graph path. Hence, if the node-associated functions satisfy the edge-induced inequalities, the desired inequality along any switching sequence follows by successive composition of the inequalities along the corresponding path. Thus, a finite graph encodes an infinite family of inequalities over all switching sequences. 

In practice, we often focus on two particularly useful path-complete graphs: \emph{complete} and \emph{co-complete} graphs.

\begin{definition}[Complete and co-complete graph]
A directed and $M$-labelled graph $\mathcal{G}=(S,E)$ is said to be \emph{complete} if $\forall p\in S\mathpunct.~ \forall m\in \langle M\rangle \mathpunct. ~\exists q\in S \colon~ (p,m,q)\in E$. Similarly, $\mathcal{G}=(S,E)$ is said to be \emph{co-complete} if $\forall q\in S\mathpunct.~ \forall m\in \langle M\rangle \mathpunct.~ \exists p\in S \colon~ (p,m,q)\in E$.
\end{definition}

\noindent A canonical family of complete (resp. co-complete) graphs is provided by the primal (resp. dual) De Bruijn graphs \cite{deBruijn_1946}, which have been extensively used in path-complete Lyapunov stability analysis and shown to generate non-conservative hierarchies \cite{AJPR:14,DebDelRosJun2022_NAHS}. 

\begin{remark}[Generalization to constrained switching]
    Although we focus on path-complete graphs, our framework naturally extends to constrained switching by choosing a graph whose language contains all admissible switching sequences, as in~\cite{PEDJ_2016}. For simplicity, we state our results in the path-complete setting but their extension to  constrained switching requires only minor modifications.    
\end{remark}

\section{Theoretical Results}

This section introduces the theoretical foundation of our framework: path-complete ranking supermartingales for proving almost-sure reachability, and path-complete reach-avoid certificates for probabilistic reach-avoid guarantees.

\subsection{Path-complete ranking supermartingales}

In this section, we consider the problem of \emph{almost-sure reachability under arbitrary switching}. Given a target set $A \in \Sigma$, the objective is to establish that
    \begin{align}\label{eqn:def-as-reach-switched}
    \forall \sigma : \Nat \to \abr{M} \colon~
    \Prob_\mu^\sigma ( \exists k \in \Nat \mathpunct. \mc{k} \in A ) ~=~ 1.
    \end{align}
A standard approach \cite{ProbTermToolAmber2021,DBLP:conf/esop/MoosbruggerBKK21,DBLP:conf/cav/ChakarovS13,DBLP:conf/cav/ChatterjeeFG16} for certifying almost-sure reachability relies on the synthesis of a \emph{common ranking supermartingale}, namely a measurable function $V : X \to \Real_{\geq 0}$ satisfying 
\[
    \forall m \in \abr{M} \mathpunct. ~ \forall x \in X \setminus A\mathpunct. ~ P_m V (x) ~\leq~ V(x) - \varepsilon,
    \]
for some $\varepsilon > 0$.

\subsubsection{Main result}

Unlike (common) Lyapunov functions for deterministic switching systems, which characterize stability \cite{Lib03}, ranking supermartingales are not complete for almost-sure reachability \cite{DBLP:conf/popl/FioritiH15}. To reduce this conservatism, we introduce \emph{path-complete ranking supermartingales}, a less conservative graph-based generalization of common ranking supermartingales.

\begin{definition}[Path-complete Ranking Supermartingale]\label{def:PC-RSM}
Let $F = ( P_m : m \in  \abr{M})$ be a switching stochastic system on state space $(X, \Sigma)$ with $M \in \Nat_{\geq 1}$ probability kernels. We say that a pair $(\mathcal{G} = (S,E), \{V_s : s \in S\})$ is a \emph{path-complete ranking supermartingale} (PC-RSM for short) for the target set $A \in \Sigma$ if $\mathcal{G}$ is a path-complete over the alphabet $\abr{M}$ and $\{V_s: X \to \Real_{\geq 0}\}$ is a finite collection of measurable functions such that
    \begin{equation}\label{eqn:pc-rsm-drift}
    \forall (s, m, d) \in E \mathpunct.~     \forall x \in X \setminus A\colon ~  P_m V_{d}(x) ~\leq~ V_{s}(x) - \varepsilon,
    \end{equation}
for some $\varepsilon > 0$.
\end{definition}

\begin{remark}[Common ranking supermartingale] Note that a \emph{common} ranking supermartingale is a special case of a \emph{path-complete} ranking supermartingale, where the graph has a single node, and a self-loop for each $m \in \abr{M}$.
\end{remark}

Recall the notion of the first-hitting time of a set $\tau_A = \inf\{ t \in \Nat  \colon \Phi_t \in A \}$. \Cref{thm:pcrs-proves-as-reach} establishes that if there exists a path-complete ranking supermartingale, then the number of steps to reach $A$ is almost-surely finite, with the time to reach $A$ also finite in expectation, under arbitrary switching.

\begin{theorem}\label{thm:pcrs-proves-as-reach}
Let $F = ( P_m : m \in  \abr{M})$ be a switching stochastic system on state space $(X, \Sigma)$ with $M \in \Nat_{\geq 1}$ probability kernels, and let $\mu : \Sigma \to [0, 1]$ be an initial probability distribution.
Suppose $(\mathcal{G} =(S, E), \{ V_s : s \in S\})$ is a PC-RSM for target set $A \in \Sigma$ satisfying the additional property that 
\begin{equation}\label{eqn:EV0-UB}
    \max_{s \in S} \mu V_s ~<~ \infty.
\end{equation}
Then we may conclude:
\begin{enumerate}
    \item Almost-sure reachability:
    \begin{equation}\label{eqn:AS-Reach}
    \inf_{\sigma \in \langle M \rangle^\Nat} ~\Prob_{\mu}^\sigma (\tau_A < \infty) ~=~ 1, 
    \end{equation}
    
    \item Uniformly upper bounded expected first hitting time:
    \begin{equation}\label{eqn:UB-ETA} 
    \sup_{\sigma \in \langle M \rangle^\Nat} \Expect_\mu^\sigma( \tau_A  ) ~\leq~ 
    \frac{1}{\varepsilon}
    \max_{s \in S} \mu V_s
    .
    \end{equation}
\end{enumerate}
\end{theorem}

\begin{proof}
    Fix an arbitrary switching signal $\sigma : \Nat \to \langle M \rangle$. 
    Since $\mathcal{G}$ is path-complete and finite, the tree of finite paths is infinite yet finitely branching, so by K{\"o}nig's Lemma \cite[Theorem 3.2]{harris2008combinatorics}
    there exists an infinite path $ (s_k : k \in \Nat) \in S^\Nat$ for which $(s_k, \sigma(k), s_{k +1}) \in E$ for every $k \in \Nat$. Following this, we define a sequence of random variables $ Z_k : X^\Nat \to \Real_{\geq 0} $
by 
\[
    Z_k (\omega) ~:=~ V_{s_k} (\Phi_k(\omega)), 
\]
which is adapted owing to the fact that the switching sequence $\sigma$ is fixed.
Note that when $k < \tau_A$, we have that $\Phi_k \in X \setminus A$.
By \cref{eqn:pc-rsm-drift} and \cref{eqn:post-exp-kernel} this implies
\begin{align}\label{eqn:zk-drift}
    k < \tau_A \implies 
    \Expect_\mu^\sigma(Z_{k + 1} \mid \mathcal{F}_k) 
    \leq Z_k - \varepsilon
    \text{ holds $\Prob_\mu^\sigma$-a.s.}
\end{align}
We define $W_k : X^\Nat \to \Real_{\geq 0}$ to be the following stopped process:
\[
    W_k ~:=~ \begin{cases}
        Z_k, &k < \tau_A,\\
        Z_{\tau_A}, & k \geq \tau_A. 
    \end{cases}
\]
We next show that $\forall k \in \Nat$:
    \begin{equation} \label{eqn:sm-condW}
    \Expect_\mu^\sigma( W_{k+1} \mid \mathcal{F}_k ) ~\leq~ W_{k} - \varepsilon \cdot \ind{ k < \tau_A } \text{ holds }\Prob_{\mu}^\sigma\text{-a.s.}
    \end{equation}
To this end, we let $k \in \Nat$ and argue as follows using \cref{eqn:zk-drift} and properties of conditional expectations:
\begin{align}
    &\Expect_\mu^\sigma( 
    W_{k+1} \mid \mathcal{F}_k
    ) \nonumber \\
    & = \Expect_\mu^\sigma( 
    Z_{\tau_A} \cdot \ind{ k \geq \tau_A } + Z_{k+1} \cdot \ind{ k < \tau_A} \mid \mathcal{F}_k ) \nonumber \\
    & =  \ind{ k \geq \tau_A } \cdot
    Z_{\tau_A} + \ind{k < \tau_A}\cdot
    \Expect_\mu^\sigma( Z_{k+1}   \mid \mathcal{F}_k ) \nonumber \\
    & \leq \ind{k \geq \tau_A} \cdot
    Z_{\tau_A} + \ind{k < \tau_A}\cdot \left(Z_k - \varepsilon\right) \nonumber\\
    &= \ind{k \geq \tau_A} \cdot
    W_{k} + \ind{k < \tau_A}\cdot \left(W_k - \varepsilon\right) \nonumber\\
    &= W_k - \varepsilon \cdot \ind{ k < \tau_A }, \nonumber
\end{align}
which proves the claim \eqref{eqn:sm-condW}.

Next, we establish that the process $W_k$ meets the requirements of a non-negative supermartingale, namely, that in addition to the property \eqref{eqn:sm-condW} already established, it is non-negative, adapted, and integrable. The non-negativity and adaptedness of $W_k$ follow immediately from the fact that $Z_k$ is non-negative and adapted, since $W_k$ is precisely $Z_k$ stopped at $\tau_A$.
The integrability of $W_k$ follows from its non-negativity, and \eqref{eqn:sm-condW}, which yield:
\[
    \Expect_\mu^\sigma( |W_k| ) ~=~
    \Expect_\mu^\sigma( W_k ) 
    ~\leq~ 
    \Expect_\mu^\sigma( W_0 ).
\]
In turn, $\Expect_\mu^\sigma( W_0 ) = \Expect_\mu^\sigma ( V_{s_0}(\Phi_0)) \leq \max_{s \in S} \mu V_s$ which is finite by \cref{eqn:EV0-UB}, proves integrability of $W_k$.

Next we show that the expected value of $\tau_A$ is finite.
Define 
    \[
    Q_k ~:=~ W_k + \varepsilon \cdot \min(k, \tau_A).
    \]
First, we note that
\begin{align}
    &\Expect_\mu^{\sigma}(
    Q_{k+1} \mid \mathcal{F}_k
    ), \nonumber\\
    &=
    \Expect_\mu^{\sigma}(
    W_{k+1} + \varepsilon \cdot  \min(k+1, \tau_A) \mid \mathcal{F}_k
    ),
    \nonumber \\
    &= \Expect_\mu^\sigma(W_{k+1} \mid \mathcal{F}_k) 
    + \varepsilon 
    \cdot 
    \Expect_\mu^\sigma( 
    \min(k+1, \tau_A)
    \mid \mathcal{F}_k), \nonumber \\
    &\leq 
    W_{k} - \varepsilon \cdot \ind{k < \tau_A}
    + \varepsilon \cdot \Expect_\mu^\sigma( 
    \min(k + 1, \tau_A)
    \mid \mathcal{F}_k
    ). \nonumber
\end{align}
We observe that $\min(k+1, \tau_A)$ is $\mathcal{F}_k$-measurable and 
    \[
    \min(k+1, \tau_A) - \ind{ k < \tau_A } ~=~ \min(k, \tau_A). 
    \] 
Applying these facts, we conclude:
    \[
    \Expect_\mu^{\sigma}(Q_{k+1} \mid \mathcal{F}_k ) ~\leq~ W_k + \varepsilon \cdot \min(k, \tau_A) ~=~ Q_k.
    \]
That is, $Q_k$ is a non-negative supermartingale (whose integrability and adaptedness follows from the corresponding properties of $W_k$, together with the fact that $\min(k, \tau_A) \leq k$ is bounded).
By the convergence theorem for non-negative supermartingales \cite[Theorem 5.2.9]{Durrett2010}, we conclude that there exists a random variable $Q_\infty : X^\Nat \to \Real_{\geq 0}$ such that 
\begin{align}
    &\Prob_\mu^\sigma(
    \lim_{k \to \infty} Q_k = Q_\infty
    ) = 1, \nonumber\\
    &\Expect_\mu^\sigma( Q_\infty ) \leq \Expect_\mu^\sigma( Q_0 ) . \nonumber
\end{align}
We observe that the following equalities hold $\Prob_\mu^\sigma$-almost surely:
    \[
    Q_\infty ~=~ \lim_{k \to \infty} Q_k ~=~ \lim_{k \to \infty} W_k + \varepsilon \lim_{k \to \infty} \min(k , \tau_A). 
    \]
Since $W_k$ is by \cref{eqn:sm-condW} itself a non-negative supermartingale, it also converges almost-surely to a $W_\infty$ with $\Expect_\mu^\sigma(W_\infty) < \infty$. Also, $\lim_{k \to \infty} \min(k, \tau_A) = \tau_A$. So we have almost surely that
    \[
    Q_\infty ~=~ W_\infty + \varepsilon \cdot \tau_A,
    \]
and so 
    \[
    \Expect_\mu^\sigma( Q_\infty ) ~=~ \Expect_\mu^\sigma(W_\infty) + \varepsilon \Expect_\mu^\sigma( \tau_A  ).
    \]
Recalling that $\Expect_\mu^\sigma(W_\infty) \geq 0$ and $\Expect_\mu^\sigma( Q_\infty ) \leq \Expect_\mu^\sigma(Q_0) $, we conclude that $\Expect_\mu^\sigma( \tau_A  ) \leq \frac{1}{\varepsilon}\Expect_\mu^\sigma(Q_0)$. Moreover, since $\Expect_\mu^\sigma(Q_0) = \Expect_\mu^\sigma(V_{s_0} (\Phi_0))$, 
\[
    \Expect_\mu^\sigma( \tau_A  )
    ~\leq~
    \frac{1}{\varepsilon}
    \Expect_\mu^\sigma(V_{s_0} (\Phi_0)) ~=~ 
    \frac{1}{\varepsilon}
    \mu V_{s_0}
    ~\leq~ 
    \frac{1}{\varepsilon}
    \max_{s \in S}
    \mu 
    V_s.
\]
Since this holds true for every switching sequence, we conclude that 
    \[
    \forall \sigma : \Nat \to \langle M \rangle \colon~ 
    \Expect_\mu^\sigma(\tau_A) ~\leq~ \frac{1}{\varepsilon}
    \max_{s \in S}
    \mu V_s,
    \]
with the upper bound $\frac{1}{\varepsilon} \max_{s \in S} \mu V_s$ being finite owing to \cref{eqn:EV0-UB}. This establishes \cref{eqn:UB-ETA}. Finally, since $\tau_A$ is finite in expectation across every switching sequence, it is almost-surely finite for every switching sequence \cite[Lemma 26(i)]{Pollard_2001}, which establishes \eqref{eqn:AS-Reach}.
\end{proof}

\subsubsection{Practical quadratic implementation}

In order to obtain tractable synthesis conditions, we specialize \cref{thm:pcrs-proves-as-reach} to switched stochastic systems with random linear dynamics, as defined in~\cref{Exmp:RandomLinearDynamics}, Euclidean reachability specifications and the template of quadratic polynomials. More concretely, we seek to prove that the system \textit{reaches $\mathcal{B}_{r_\text{target}}$ almost-surely} and does so in finite expected time, where $\mathcal{B}_r = \{ x \in \Real^d \colon \lVert x \rVert_2 \leq r\}$.

\begin{proposition}\label{prop:PC-RSM-LMI-Quad}
Let $(S, E)$ be a path-complete graph, $x_0 \in \Real^d$ an initial state, and $r_\text{target}$ a positive real number.
Let there be $M$ switching modes, where for a given switching mode $1 \leq m \leq M$ we have a probability kernel $P_m$ which defines a distribution over a set of $K$ matrices:
\[
    P_m ~:=~ \{ (A_{m, 1}, p_{m, 1}), \ldots, (A_{m,K}, p_{m,K}) \}.
\]
Suppose that for some $\varepsilon > 0$, we have that for every $s \in S$ and every $(s, m, t) \in E$,
\begin{subequations}\label{eq:main-reachability}
\begin{gather}
Q_s ~\succeq~ 0,\\[-0.2cm]
\sum_{i=1}^{K}
p_{m,i}
A_{m,i}^{\sf T}
Q_t
A_{m,i}
~\preceq~ Q_s - \varepsilon ~\mathbf{I}_{d\times d}.
\end{gather}
\end{subequations}
Then, 
    \[
    \sup_{\sigma \in \langle M \rangle^\Nat }\Expect_{x_0}^\sigma[\tau_{\mathcal{B}_{r_\text{target}}}] ~\leq~ 
    \frac{1}{\varepsilon r_\text{target}^2}
    \max_{s \in S}
    x_0^{\sf T} Q_s x_0. 
    \]
\end{proposition}

\noindent The proof is deferred to Appendix~B. The conditions in~\cref{prop:PC-RSM-LMI-Quad} do not explicitly involve $r_\text{target}$. Thus, the drift inequality is enforced throughout the target set, yielding a slightly more conservative certificate that establishes a reach-and-persist property rather than only reachability, while avoiding additional relaxations such as the S-procedure. To obtain a tight bound, we minimise $\sum_{s \in S} x_0^{\sf T} Q_s x_0$, encouraging small certificate values at the initial state. The resulting semidefinite optimisation problem contains one matrix variable per graph node and one LMI per labelled edge, so its size grows linearly with the graph.

\subsubsection{Induced common certificate}

A path-complete certificate is generally less conservative than a common certificate, but its implementation requires the knowledge of the active node of the underlying graph. This introduces a memory requirement, which can be restrictive for controller synthesis, where the controller may also depend on the active node. Consequently, the switching signal must be observable or predictable to select which controller to apply. These limitations motivate the derivation of a common certificate from a path-complete one.

For deterministic switching systems, such a construction~\cite{PhiAth19} relies on suitable pointwise minima and maxima of the functions defining an admissible path-complete certificate. The resulting common certificate is then obtained by repeatedly propagating these extrema through the graph. In the stochastic setting, however, only the propagation of the pointwise minimum remains valid. As shown below, the corresponding result for the pointwise maximum fails in general. Consequently, common certificates can only be derived for specific graph structures (such as complete graphs), and the deterministic construction~\cite{PhiAth19} cannot be extended to arbitrary graphs.

\begin{proposition}\label{Corollary:CompleteGraph}
    Consider a switching stochastic system $F$ with $M$ modes. 
    If $\mathcal{G} = (S,E)$ is complete and there exists an admissible solution $\{ V_s \}_{s \in S}$ for $F$ and $\mathcal{G}$ for a target region $A \subseteq \Real^n$, then 
    \[ V(x) ~:= ~ \min_{s \in S} V_s(x)\]
    is a common ranking supermartingale for $A$.
\end{proposition}
\begin{proof}
We first note that, by definition of a probability kernel,
    \begin{equation}\label{eqn:min-inside-kernel}
    \forall x \in \Real^n \colon~ P_m[ 
    \min_{s \in S}V_s
    ](x) ~\leq~ 
    \min_{s \in S}P_m[V_s](x).
    \end{equation}

\noindent In parallel, by completeness of $\mathcal{G}$ and by admissibility of $\{V_s\}_{s \in S}$, we have that for all $x \in \Real^n \setminus A$ and all $m \in \langle M \rangle$:

    \[
    \forall s \in S
    \mathpunct,
    \exists d \in S \mathpunct:~
    P_m[V_d](x) ~\leq~ V_s(x) - \varepsilon,
    \]
which implies 
    \[
    \forall s \in S
    \mathpunct:~
    \min_{d \in S} P_m[V_d](x) ~\leq~ V_s(x) - \varepsilon,
    \]
and therefore 
\begin{align}\label{eqn:min-outside-kernel}
    \min_{d \in S} P_m[V_d](x) \leq \min_{s \in S} V_s(x) - \varepsilon.
\end{align}
We combine 
\cref{eqn:min-inside-kernel} with
\cref{eqn:min-outside-kernel}
to conclude that 
        \begin{equation}
        \forall x \in \Real^n \setminus A \colon~ 
         P_m [\min_{s \in S} V_s(x) ]  ~\leq~ \min_{s \in S} V_{s}(x) - \varepsilon,
        \end{equation}
for all $m \in \langle M \rangle$. Therefore $ V(x) := \min_{s \in S} V_s(x) $  fulfils the defining requirement of a common ranking supermartingale for the target region $A$.
\end{proof}

\begin{remark}[Failure of the dual construction]
In the deterministic setting, the construction of a common certificate relies on both minimum and maximum propagation. A stochastic analogue would require a dual version of~\cref{eqn:min-inside-kernel} with the pointwise maximum $\max_{q \in Q} V_q$. While  
\[ P_m \left[ \max_{q \in Q} V_q\right](x) ~ \geq ~ \max_{q \in Q} P_m[V_q](x), \]
holds, the reverse inequality generally does not hold because pointwise maximiser might depend on the integration variable of the kernel. Consequently, unlike in the deterministic case, the maximum cannot be propagated through the kernel by selecting a single function.
\end{remark}

The previous remark highlights a fundamental difference between deterministic and stochastic switching systems. In the deterministic setting, the construction of a common certificate from a path-complete one relies symmetrically on pointwise minima and maxima. In contrast, the averaging performed by a probabilistic kernel preserves the order induced by the minimum but does not preserve the identity of the maximizing function. As a result, the deterministic construction cannot be directly transferred to the stochastic framework. Moreover, the converse implication does not hold in general. Indeed, there exist switching stochastic systems that admit a path-complete ranking supermartingale, while no common ranking supermartingale exists. Consequently, path-complete ranking supermartingales are strictly more expressive than common ranking supermartingales in the stochastic setting. The following example illustrates this separation.

\begin{example}\label{ex:no-common-but-exists-cocomplete}
    
Consider the finite-state switching stochastic system as introduced in~\cref{Exmp:SwitchedMarkovChains} with the Markov chains illustrated in~\cref{fig:example-no-common-certificate}. This system has the property that any time-dependent switching sequence leads to the state $x_0$ being reached almost-surely. This is because
\[
    \Prob^\sigma_{x_1}(\Omega \setminus \text{Reach }\{x_0\}) = 
    \Prob^\sigma_{x_1}(
    \forall n \in \Nat \mathpunct. \Phi_n = x_{\sigma(n)}) = 0,
\]
since the trajectory $(x_{\sigma(0)}, x_{\sigma(1)},\ldots) \in \{x_1, x_2\}^\Nat$ has probability zero under $\Prob^\sigma_{x_1}$.

However, despite satisfying this reachability property, the system does not admit a common ranking supermartingale certifying reachability to the set $\{x_0\}$, since the corresponding system of inequalities is infeasible, as shown in Appendix~A. Furthermore, since any complete graph-based certificate induces a common certificate (\cref{Corollary:CompleteGraph}), there cannot exist any path-complete ranking supermartingale, with respect to a \textit{complete} graph, for this system.

However, the (co-complete) dual De Bruijn graph of order $1$, illustrated in~\Cref{fig:graph-cocomplete-pc-rsm} admits a path-complete ranking supermartingale witnessing the reachability property in question. The functions $V_a$ and $V_b$ defined as 
\begin{align}
    &V_a(x_0) = 0, \qquad V_a(x_1) = 3\varepsilon, \qquad  V_a(x_2) = \varepsilon, \nonumber \\
    &V_b(x_0) = 0, \qquad V_b(x_1) = \varepsilon, \qquad V_b(x_2) = 3 \varepsilon, \nonumber 
\end{align}
satisfy the graph-induced inequalities. A detailed justification of these statements is provided in Appendix~A. \hfill $\triangle$

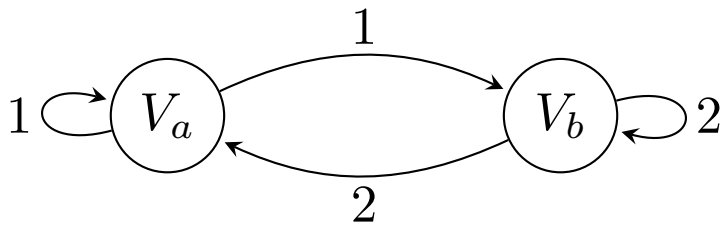
\begin{figure}[t!]
    \centering
    \begin{tikzpicture}[
      >=stealth,
      shorten >=1pt,
      gnode/.style={circle, draw, inner sep=1.5pt, minimum size=7.5mm},
      lab/.style={inner sep=2pt}
    ]
    \node[gnode] (a) at (0, 0)   {$V_a$};
    \node[gnode] (b) at (2.6, 0) {$V_b$};
    \path[->]
      (a) edge[loop left]    node[lab] {$1$} ()
      (a) edge[bend left=25] node[lab, above] {$1$} (b)
      (b) edge[loop right]   node[lab] {$2$} ()
      (b) edge[bend left=25] node[lab, below] {$2$} (a);
  \end{tikzpicture}
    \caption{The dual De Bruijn graph of order $1$ over $\langle 2 \rangle$.}
    \label{fig:graph-cocomplete-pc-rsm}
\end{figure}

\end{example}

\subsection{Quantitative reach-avoid path-complete certificates}

We now consider the quantitative reach-avoid problem under arbitrary switching. Given a target set $T$ and an unsafe set $U$, the event of \textit{reaching $T$ while avoiding $U$} consists of trajectories belonging to the following set:
\begin{align}
    {\sf RA}(T,U) &= 
    \left\{ 
    \exists t \in \Nat \mathpunct. 
    \Phi_t \in T \land \forall t^\prime \leq t \mathpunct. \Phi_{t^\prime} \notin U
    \right\}, \nonumber \\
    &= \{ 
    \tau_T < \infty \land \tau_U > \tau_T
    \}. \nonumber
\end{align}
Given an initial state $x_0 \in X$, our objective is to compute a lower bound on the worst-case probability of reaching $T$ while avoiding $U$, \textit{i.e.}, we seek $p \in [0,1]$ for which
    \[ \inf_{\sigma \in \langle M \rangle^{\Nat}} \Prob^\sigma_{x_0}\left[
    {\sf RA}(T, U)
    \right] ~\geq~ p. \]

\noindent A standard approach to certifying such probabilistic guarantees relies on the synthesis of a \emph{reach-avoid supermartingale}.

\subsubsection{Main result} 

We now introduce the path-complete counterpart of reach-avoid supermartingale certificates. 

\begin{theorem} \label{thm:graph-reach-avoid-sound}
Let $(X, \Sigma)$ be a measurable state space, $T \in \Sigma$ a target region, $U \in \Sigma$ an unsafe region, and let $\{ P_m : m \in \langle M \rangle \}$ denote a switching stochastic system with initial state $x_0 \in X$. Suppose $\mathcal{G} = (S, E)$ is a path-complete graph over $\langle M \rangle$, and $\{ V_s : s \in S \}$ is a finite set of non-negative measurable functions $V_s : X \to \Real_{\geq  0}$, such that for every $s\in S$, every $x\in X$, and every $(s,m,t)\in E$, the following hold:
\begin{subequations}
\begin{align}
V_s(x_0) &\le 1, \label{eqn:rasm-init}\\
x\in U &\implies V_s(x)>\lambda,\\
x\notin T &\implies V_s(x)\ge\delta,\\
x\notin T \text{ and } V_s(x)\le\lambda
&\implies P_m[V_t](x)\le\gamma V_s(x),
\end{align}
\end{subequations}

\noindent for some $\lambda, \delta > 0$ and $\gamma \in (0, 1)$. Then
    \[
    \inf_{\sigma \in \langle M \rangle^\Nat }\Prob^\sigma_{x_0}\left[
    {\sf RA}(T, U)
    \right]
    ~\geq~ 1 - \frac{1}{\lambda}\gamma^{N},
    \]
where $N$ is an almost-sure lower bound upon the number of steps needed to exit the set $\{ x \in X \mid \max_{s \in S} V_s(x) \leq \lambda \}$ from the initial state $x_0$ under any switching signal $\sigma$.
\end{theorem}
\begin{proof}
Appendix~C.
\end{proof}

\subsubsection{Practical quadratic implementation}

We specialize \cref{thm:graph-reach-avoid-sound} to switched stochastic systems with random linear dynamics to obtain a tractable set of LMIs.

\begin{proposition} \label{Thm:ReachAvoidQuad}
Let $(S, E)$ be a path-complete graph, $x_0 \in \Real^d$ an initial state, and $r_\text{target} < r_\text{safe}$ be positive real numbers. 
Let there be $M$ switching modes, where for a given switching mode $1 \leq m \leq M$ we have a probability kernel $P_m$ which defines a distribution over a set of $K$ matrices:
\[
    P_m ~:=~ \{ (A_{m, 1}, p_{m, 1}), \ldots, (A_{m,K}, p_{m,K}) \}.
\]
Suppose that, for some $\lambda > 0$ and $\gamma \in (0, 1)$, we have that for every
$s\in S$ and every $(s,m,t)\in E$,
\begin{subequations}\label{eq:main-rasm}
\begin{gather}
Q_s \succeq 0,\\
x_0^{\sf T}Q_sx_0\le1,
\label{eqn:initial-rasm-certificate}
\\
r_\text{safe}^2 Q_s - \lambda \mathbf{I}_{d \times d} \succeq 0,
\\
\sum_{i=1}^{K}
p_{m,i}
A_{m,i}^{\sf T}
Q_t
A_{m,i}
\preceq \gamma Q_s.
\label{eqn:main-rasm-constraint}
\end{gather}
\end{subequations}

\noindent Then, 
    \[
    \inf_{\sigma \in \langle M \rangle^\Nat}
    \Prob_{x_0}^\sigma \left( 
    {\sf RA}(
    \mathcal{B}_{r_\text{target}},
    \Real^d \setminus \mathcal{B}_{r_\text{safe}}
    )
    \right)
    ~\geq~ 1 - \frac{1}{\lambda} \gamma^{N},
    \]
where $N$ is an almost-sure lower bound upon the number of steps needed to exit the set $
\{ 
x \in \Real^d \mid \max_{s \in S} x^{\sf T} Q_s x \leq \lambda
\}$
from the initial state $x_0$ under any switching signal $\sigma$.
\end{proposition}

\noindent The proof is deferred to Appendix~D. For a fixed $\gamma \in (0,1)$, the conditions of \Cref{Thm:ReachAvoidQuad} are linear in $(\{Q_s\}_{s \in S}, \lambda)$; we therefore solve them as a semidefinite program that maximises $\lambda$. We then compute a sound lower bound for $N$ using a breadth-first search from the initial state over all possible transitions.

\begin{remark} 
While \cref{prop:PC-RSM-LMI-Quad,Thm:ReachAvoidQuad} yield tractable LMI conditions applicable to quadratic certificates and random linear dynamics, our theoretical results \cref{thm:pcrs-proves-as-reach,thm:graph-reach-avoid-sound} may be applied more broadly. We remark that the framework may be applied to switched stochastic systems with polynomial dynamics, provided that the certificate conditions may be reduced to a suitable decision procedure, for example using SOS relaxation \cite[Section IV]{Prajna2007Barrier}. 
\end{remark}

\section{Experimental Evaluation}

We illustrate the benefits of path-complete certificates on switched systems admitting no common quadratic certificate. All experiments were run on a MacBook Pro (M3 Pro CPU, 18 GB RAM) using CVXPY \cite{diamond2016cvxpy,agrawal2018rewriting}
and Clarabel \cite{Clarabel_2024}.

\begin{example}
\label{ex:no-common-but-exists-orderZero}

\begin{figure}[b!]
    \centering
\includegraphics[width=0.75\linewidth]{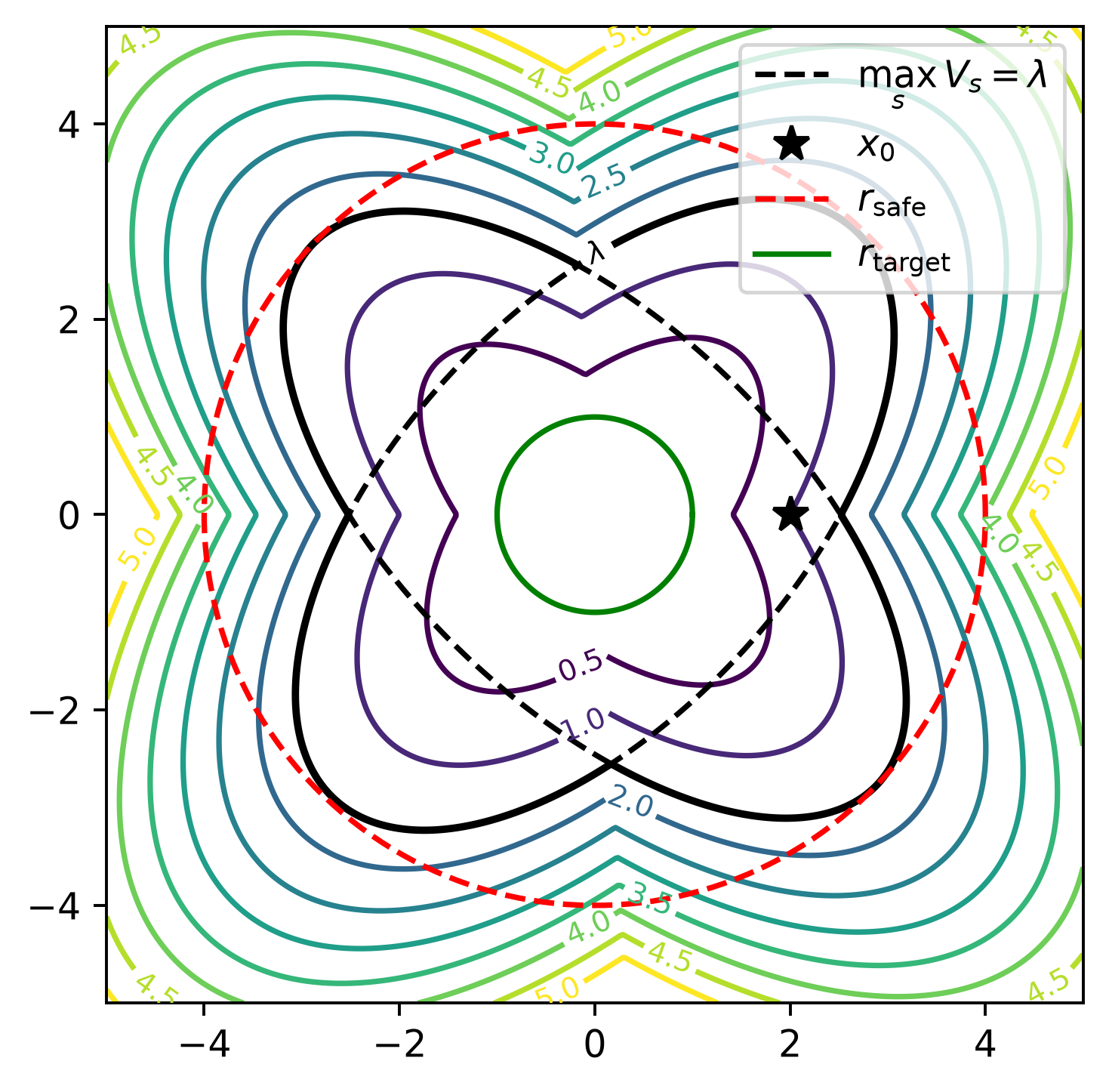}
\caption{Level-sets of a min-of-quadratics reach-avoidance supermartingale induced by an order 1 primal de Bruijn graph (\cref{ex:no-common-but-exists-orderZero}). The bold curve marks the threshold level $\lambda$, and the dashed curve bounds the region whose exit time from $x_0$ determines $N$.}        
    \label{fig:min-of-quadratics-rasm}
\end{figure}

Inspired by~\cite[Example III.4]{PhiAth19}, we define the matrices
    \[
    \setlength{\arraycolsep}{1.5pt}
    A_1 = \alpha \begin{bmatrix}
        1.3 & 0 \\
        1 & 0.3 
    \end{bmatrix},A_2 = \alpha
    \begin{bmatrix}
        -0.3 & 1 \\
        0 & -1.3
    \end{bmatrix},\\
    A_3 = 1.2
    \begin{bmatrix}
        1 & 0 \\
        0 & 1
    \end{bmatrix}
    \]
with $\alpha = \frac{1}{1.4}$, and consider the switching stochastic system defined by
    \begin{align*}
    & P_1 = \{ (A_1, 0.01), (A_2, 0.98), (A_3, 0.01) \},\\
    \text{and }~ & P_2 = \{ (A_1, 0.98), (A_2, 0.01), (A_3, 0.01) \},
    \end{align*}
cf.\ \cref{Exmp:RandomLinearDynamics}. For this system, we aim to establish a lower-bound upon the probability of reaching a target ball with $r_\text{target} = 1$ while never escaping the ball with radius $r_\text{safe} = 4$, from an initial state $x_0 = [2, 0 ]^{\sf T}$. 
Using~\cref{Thm:ReachAvoidQuad} with $\gamma = 0.98$, we find that no common quadratic certificate exists, whereas the LMIs associated with the order-$1$ primal and dual De Bruijn graphs are feasible,
yielding a non-trivial lower bound on the reach-avoid probability, as summarized in~\cref{tab:common-fails-but-order-1-exists} and shown for the primal graph in~\cref{fig:min-of-quadratics-rasm}.
\hfill $\triangle$

\begin{table}[h!]
    \centering
    \renewcommand{\arraystretch}{1.15}
    \begin{tabular}{|c|c|c|}
        \hline 
         \textbf{Order} & \textbf{Hierarchy} & $ \underset{
         \sigma \in \langle M \rangle^\Nat
         }{\inf}
         \Prob_{x_0}^\sigma[ \textsf{RA} ] \geq \textbf{?}
         $
         \\
         \hline 
         Common & --- & infeasible \\
        1 & primal & 0.38 \\
        1 & dual & 0.18 \\
         \hline 
    \end{tabular}
    \caption{
    Feasibility of graph-based LMIs for proving lower-bounds upon the worst-case probability of reach-avoidance for \Cref{ex:no-common-but-exists-orderZero}.
    }
    \label{tab:common-fails-but-order-1-exists}
    \vspace{-0.8cm}
\end{table}

\end{example}

\begin{example}
\label{ex:switched-2d-cocomplete}
We consider the matrices
    \[
    R = \begin{bmatrix}
        0 & -1 \\
        1 & 0
    \end{bmatrix},
    \quad
    A = \begin{bmatrix}
        1/2 & 0\\
        0 & 1
    \end{bmatrix},
    \quad 
    B = 
    \begin{bmatrix}
        1 & 0 \\
        0 & 1/2
    \end{bmatrix}
    \]
and we define the switching stochastic system as
\begin{align}
    P_1 & = \{ (A, 0.5), (RA, 0.5) \},\nonumber \\
     \text{and }~ P_2 & = \{ (B, 0.5), (RB, 0.5)\}, \nonumber
\end{align}
cf.\ \cref{Exmp:RandomLinearDynamics}. We consider the target set  $\mathcal{B}_{1}$. Starting from $x_0 = [2, 0]^\top$, the system almost surely reaches the target set under arbitrary switching since, with probability one, each coordinate is contracted infinitely often.
However, no common ranking supermartingale witnessing almost sure reachability exists. Indeed, for any state there exists a state-based feedback adversary, that at each time selects mode $P_2$ if the current state $\Phi_n$ lies on the $x$-axis and $P_1$ if the current state lies on the $y$-axis. Such a state-feedback adversary leads to a trajectory that never leaves the set $\{ (2, 0), (0, 2), (-2, 0), (0, -2) \}$, and which therefore never reaches the target region $\mathcal{B}_{1}$. We obtain solutions as indicated in \cref{tab:as-reach-scaleaxis-quarterturn}. \hfill $\triangle$

\begin{table}[h!]
    \centering
    \renewcommand{\arraystretch}{1.15}
    \begin{tabular}{|c|c|c|c|}
    \hline
    \textbf{Order} & \textbf{Hierarchy} & \textbf{Outcome} & \textbf{$ \displaystyle \sup_{\sigma \in \langle M \rangle^\Nat }\Expect_{x_0}^\sigma[\tau_{\mathcal{B}_1}] \leq \text{?}$} \\
    \hline
    0   & common & infeasible & $\infty$ \\
    1,2,3 & primal  & infeasible & $\infty$ \\
    1   & dual    & feasible   & $14.7$ \\
    \hline
    \end{tabular}
    \caption{Feasibility of graph-based LMIs for proving that the switching stochastic system of \cref{ex:switched-2d-cocomplete} almost-surely reaches $\mathcal{B}_1$. We observe that, under quadratic templates, a common certificate does not exist, and neither does a certificate exist for a primal de Bruijn graph of order $\leq 3$. We find that a co-complete graph (instance of the dual de Bruijn hierarchy of order 1) suffices to admit a witness and prove the desired almost-sure reachability property.}
    \label{tab:as-reach-scaleaxis-quarterturn}
    \vspace{-0.1cm}
\end{table}

\end{example}

\section{Conclusion}

In this paper, we extended the path-complete framework for the verification of switching stochastic systems under arbitrary switching. In particular, we introduced path-complete ranking supermartingales for certifying almost-sure reachability and path-complete reach-avoid supermartingales for deriving quantitative reachability guarantees. We identified a fundamental difference between the deterministic and stochastic setting: path-complete supermartingale certificates are strictly less conservative than common certificates. Finally, we applied the proposed framework on several classes of switching stochastic systems, illustrating both its generality and its effectiveness. Future work will investigate the completeness of path-complete supermartingale certificates, particularly for finite-state systems.

\section*{Acknowledgments}

This work was supported in part by the Advanced Research and Invention Agency under the Safeguarded AI programme.
We are grateful to Greg Neustroev for insights on constraint relaxations for linear-matrix inequalities.

\bibliography{aaai2027}

\clearpage
\twocolumn[{\centering
  {\LARGE\bf Path-Complete Supermartingale Certificates\par}\vskip 0.4em
  {\Large\bf Supplementary Materials\par}\vskip 1.5em}]
\setcounter{equation}{0}\renewcommand{\theequation}{S\arabic{equation}}
\setcounter{table}{0}\renewcommand{\thetable}{S\arabic{table}}
\setcounter{figure}{0}
\setcounter{theorem}{0}\setcounter{proposition}{0}\setcounter{lemma}{0}
\setcounter{example}{0}\setcounter{definition}{0}\setcounter{remark}{0}
\setcounter{corollary}{0}

\input{supp_content}

\end{document}

%% file: supp_content.tex
\section{Technical appendix}

The appendices complement the paper with additional technical details. In particular, Appendix~A provides a detailed analysis of Example~4, including the verification of the proposed path-complete certificate. Appendix~B contains the proof of the practical synthesis conditions for almost-sure reachability in Proposition~1, specialized to random linear dynamics and quadratic certificates. Appendix~C contains the detailed proof of Theorem~2, our main result on path-complete reach-avoid supermartingales. Finally, Appendix~D proves Proposition~3, the corresponding specialization of Theorem~2 to random linear dynamics and quadratic certificates.

\subsection{Appendix~A: Additional details for Example~4}

This appendix provides additional details for Example~4. We first explain in detail why no common ranking supermartingale can certify the almost-sure reachability property. Then we verify that the functions proposed in the paper satisfy the graph-induced inequalities associated with the co-complete graph in~\Cref{fig:graph-cocomplete-pc-rsm}. \\[-0.2cm]

\setcounter{example}{3}
\begin{example} 
Consider the finite-state switching stochastic system as introduced in \cref{Exmp:SwitchedMarkovChains} obtained by switching between the two finite-state Markov chains shown in~\cref{fig:example-no-common-certificate}. The objective is to certify that the target set $\{ x_0 \}$ is reached almost-surely under arbitrary switching. Indeed, for every switching signal $\sigma$, 
    \[
    \Prob^\sigma_{x_1}(\Omega \setminus \text{Reach }\{x_0\}) = 
    \Prob^\sigma_{x_1}(
    \forall n \in \Nat \mathpunct. \Phi_n = x_{\sigma(n)}) = 0,
    \]
since the trajectory 
    \[ 
    (x_{\sigma(0)}, x_{\sigma(1)},\ldots) ~\in~ \{x_1, x_2\}^\Nat
    \]
has probability zero under $\Prob^\sigma_{x_1}$. \\[-0.2cm]

\noindent \textbf{No common certificate exists.}~ Recall that a common ranking supermartingale is a single function $V : \{ x_0, x_1, x_2 \} \to \Real_{\geq 0}$ satisfying 
    \[ 
    \forall m \in \langle M \rangle:~P_m V(x) ~ \leq ~ V(x) - \varepsilon, 
    \]
for some $\varepsilon > 0$, and every state $x \neq x_0$. In the present example, these conditions reduce to the inequalities
\begin{align}
    P_1[V](x_1) ~:=~ \frac{1}{2} V(x_1) + \frac{1}{2} V(x_2) & ~\leq~  V(x_1) - \varepsilon, \label{eqn:mode1-x1}\\
    P_1[V](x_2) ~:=~ V(x_0) & ~\leq~ V(x_2) - \varepsilon, \nonumber 
\end{align}
and 
\begin{align}
    P_2[V](x_1) ~:=~ V(x_0) & ~\leq~ V(x_1) - \varepsilon, \nonumber \\
    P_2[V](x_2) ~:=~ \frac{1}{2} V(x_1) + \frac{1}{2} V(x_2) & ~\leq~ V(x_2) - \varepsilon, 
    \label{eqn:mode2-x2}
\end{align}
for some $\varepsilon > 0$. This would require that the average of the non-negative quantities $V(x_1)$ and $V(x_2)$ must be strictly smaller than $V(x_1)$ and strictly smaller than $V(x_2)$, which is impossible. Equivalently, adding the two inequalities in~\cref{eqn:mode1-x1,eqn:mode2-x2} yields
    \[ 
    V(x_1) + V(x_2) ~\leq~ V(x_1) + V(x_2) - 2\varepsilon,
    \]
contradicting the assumption that $\varepsilon > 0$. Hence, no common ranking supermartingale exists, regardless of the template.

Since any complete graph-based certificate induces a common certificate by Proposition~2, there cannot exist any path-complete ranking supermartingale, with respect to a \textit{complete} graph, for this system. \\[-0.2cm]

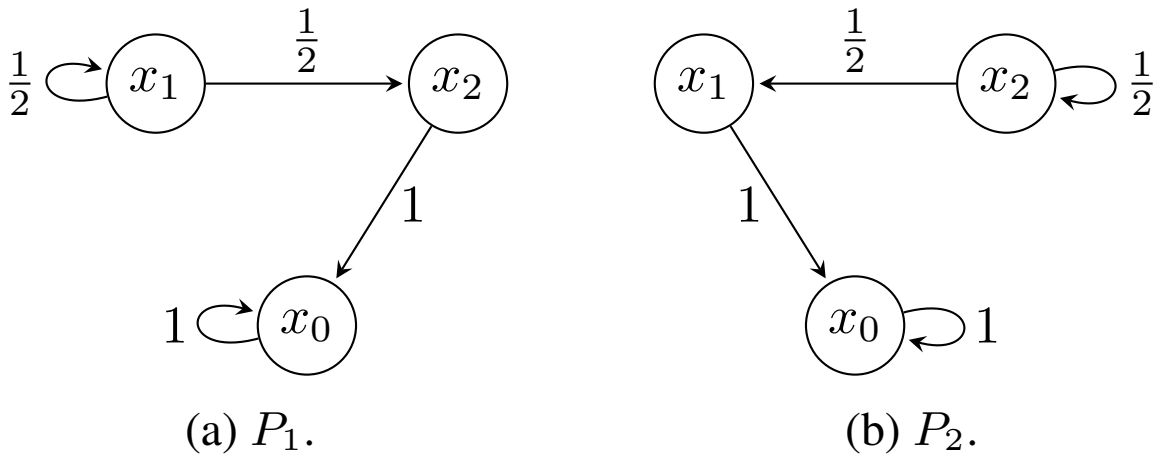
\begin{figure}[t!]
    \centering
    \begin{subfigure}{0.48\linewidth}
    \centering
\begin{tikzpicture}[
      >=stealth,
      shorten >=1pt,
      state/.style={circle, draw, inner sep=1.5pt, minimum size=6.5mm},
      prob/.style={inner sep=2pt}
    ]
    \begin{scope}
      \node[state] (l1) at (0, 0)    {$x_1$};
      \node[state] (l2) at (2, 0)    {$x_2$};
      \node[state] (l0) at (1, -1.6) {$x_0$};   
      \path[->]
        (l1) edge[loop left] node[prob] {$\tfrac{1}{2}$} ()
        (l1) edge             node[prob, above] {$\tfrac{1}{2}$} (l2)
        (l2) edge             node[prob, right=1pt] {$1$} (l0)
        (l0) edge[loop left] node[prob] {$1$} ();
    \end{scope}
    \end{tikzpicture}
    \caption{$P_1$.}
    \end{subfigure} \hfill
     \begin{subfigure}{0.48\linewidth}
    \centering
\begin{tikzpicture}[
      >=stealth,
      shorten >=1pt,
      state/.style={circle, draw, inner sep=1.5pt, minimum size=6.5mm},
      prob/.style={inner sep=2pt}
    ]
    \begin{scope}[xshift=4.4cm]
      \node[state] (r1) at (0, 0)    {$x_1$};
      \node[state] (r2) at (2, 0)    {$x_2$};
      \node[state] (r0) at (1, -1.6) {$x_0$};   
      \path[->]
        (r2) edge[loop right] node[prob] {$\tfrac{1}{2}$} ()
        (r2) edge             node[prob, above] {$\tfrac{1}{2}$} (r1)
        (r1) edge             node[prob, left=1pt] {$1$} (r0)
        (r0) edge[loop right] node[prob] {$1$} ();
    \end{scope}
  \end{tikzpicture}
  \caption{$P_2$.}
  \end{subfigure}
\caption{A three-state system that satisfies the almost sure reachability property of always reaching $x_0$ under every switching signal, admits no common ranking supermartingale, and for which a graph-based certificate exists under a given co-complete graph.}
\label{fig:example-no-common-certificate}
\end{figure}

\noindent \textbf{A path-complete certificate exists.}~ However, we can prove that the (co-complete) dual De Bruijn graph of order $1$, illustrated in~\Cref{fig:graph-cocomplete-pc-rsm}, admits an admissible path-complete ranking supermartingale witnessing the reachability property in question. Indeed, let us verify that the functions $V_a$ and $V_b$, defined by 
    \begin{equation} \label{Eq:DefV_a}
    V_a(x_0) := 0, \qquad V_a(x_1) := 3\varepsilon, \qquad  V_a(x_2) := \varepsilon, 
    \end{equation}
and 
    \begin{equation} \label{Eq:DefV_b}
    V_b(x_0) := 0, \qquad V_b(x_1) := \varepsilon, \qquad V_b(x_2) := 3 \varepsilon, 
    \end{equation}
satisfy the graph-induced inequalities. By definition, every edge $(i,m,j) \in E$ requires 
    \[ 
    P_m [V_j] (x) ~ \leq ~ V_i(x) - \varepsilon
    \]
to hold for every state $x \neq x_0$. Therefore, each edge gives rise to exactly two inequalities. We verify all of them: 

\begin{figure}[b!]
    \centering
    \begin{tikzpicture}[
      >=stealth,
      shorten >=1pt,
      gnode/.style={circle, draw, inner sep=1.5pt, minimum size=7.5mm},
      lab/.style={inner sep=2pt}
    ]
    \node[gnode] (a) at (0, 0)   {$a$};
    \node[gnode] (b) at (2.6, 0) {$b$};
    \path[->]
      (a) edge[loop left]    node[lab] {$1$} ()
      (a) edge[bend left=25] node[lab, above] {$1$} (b)
      (b) edge[loop right]   node[lab] {$2$} ()
      (b) edge[bend left=25] node[lab, below] {$2$} (a);
  \end{tikzpicture}
    \caption{The dual De Bruijn graph of order $1$ over $\langle 2 \rangle$.}
    \label{fig:graph-cocomplete-pc-rsm}
\end{figure}

\begin{enumerate}
\item[-] the edge $(a, 1, a)$, evaluated 
\[
\begin{array}{lrcl}
     \text{at } x_1: & P_1 [V_a] (x_1) & := & \frac{1}{2} V_a(x_1) + \frac{1}{2}V_a(x_2), \\[0.1cm]
     & & \overset{\eqref{Eq:DefV_a}}{=} & 2 \varepsilon, \\[0.05cm]
     & & \overset{\eqref{Eq:DefV_a}}{\leq} & V_a(x_1) - \varepsilon;\\[0.2cm]
     \text{at } x_2: & P_1 [V_a] (x_2) & := &  V_a(x_0), \\[0.1cm]
     & & \overset{\eqref{Eq:DefV_a}}{=} & 0, \\[0.05cm]
     & & \overset{\eqref{Eq:DefV_a}}{\leq} & V_a(x_2) - \varepsilon;
\end{array} 
\]
\item[-] the edge $(a, 1, b)$, evaluated  
\[
\begin{array}{lrcl}
    \text{at } x_1: & P_1[V_b] (x_1) & := & \frac{1}{2}V_b(x_1) + \frac{1}{2} V_b(x_2) \\[0.1cm]
    & & \overset{\eqref{Eq:DefV_b}}{=} & 2\varepsilon,\\[0.05cm]
    & & \overset{\eqref{Eq:DefV_a}}{\leq} & V_a(x_1)- \varepsilon; \\[0.2cm]
    \text{at } x_2: &P_1[V_b](x_2) & := & V_b(x_0) \\[0.1cm]
     & & \overset{\eqref{Eq:DefV_b}}{=} & 0, \\[0.05cm]
     & & \overset{\eqref{Eq:DefV_a}}{\leq} & V_a(x_2) - \varepsilon;
\end{array} 
\]
\item[-] the edge $(b, 2, b)$, evaluated
\[
\begin{array}{lrcl}    
     \text{at } x_1: & P_2[V_b](x_1) & := & V_b(x_0) \\[0.1cm]
     & & \overset{\eqref{Eq:DefV_b}}{=} & 0, \\[0.05cm]
     &  & \overset{\eqref{Eq:DefV_b}}{\leq} & V_b(x_1) - \varepsilon; \\[0.2cm]
    \text{at } x_2: & P_2[V_b](x_2) & := & \frac{1}{2}V_b(x_1) + \frac{1}{2}V_b(x_2) \\[0.1cm] 
    & & \overset{\eqref{Eq:DefV_b}}{=} & 2 \varepsilon \\[0.05cm] 
    & & \overset{\eqref{Eq:DefV_b}}{\leq} & V_b(x_2) - \varepsilon; 
\end{array} 
\]
\item[-] the edge $(b, 2, a)$, evaluated
\[
\begin{array}{lrcl}
     \text{at } x_1: & P_2[V_a](x_1) & := & 
     V_a(x_0), \\[0.1cm]
     & & \overset{\eqref{Eq:DefV_a}}{=} & 0, \\[0.05cm]
     & & \overset{\eqref{Eq:DefV_b}}{\leq} &  V_b(x_1) - \varepsilon;
     \\[0.2cm]
     \text{at } x_2: & P_2[V_a](x_2) & := & \frac{1}{2} V_a(x_1) + \frac{1}{2}V_a(x_2), \\[0.1cm]
     & & \overset{\eqref{Eq:DefV_a}}{=} & 2 \varepsilon, \\[0.05cm]
     & & \overset{\eqref{Eq:DefV_b}}{\leq} & V_b(x_2) -\varepsilon;
\end{array}
\]
\end{enumerate} 
proving that the set of functions $\{ V_a, V_b\}$ is an admissible path-complete ranking supermartingale. \hfill $\triangle$
\end{example}

\subsection{Appendix~B: Detailed Proof of Proposition~1}\label{ssec:app-prop-1}

This appendix provides the proof of Proposition~1, obtained by specializing Theorem~1 to random linear dynamics and quadratic certificates.

\begin{proposition}\label{prop:PC-RSM-LMI-Quad}
Let $(S, E)$ be a path-complete graph, $x_0 \in \Real^d$ an initial state, and $r_\text{target}$ a positive real number.
Let there be $M$ switching modes, where for a given switching mode $1 \leq m \leq M$ we have a probability kernel $P_m$ which defines a distribution over a set of $K$ matrices:
\[
    P_m ~:=~ \{ (A_{m, 1}, p_{m, 1}), \ldots, (A_{m,K}, p_{m,K}) \}.
\]
Suppose that for some $\varepsilon > 0$, we have that for every $s \in S$ and every $(s, m, t) \in E$,
\begin{subequations}\label{eq:main-reachability}
\begin{gather}
Q_s ~\succeq~ 0, \label{eqn:non-neg-quadratic}\\
\sum_{i=1}^{K}
p_{m,i}
A_{m,i}^{\top}
Q_t
A_{m,i}
~\preceq~ Q_s - \varepsilon ~\mathbf{I}_{d\times d}.
\label{eqn:ranking-sm-drift-condition}
\end{gather}
\end{subequations}
Then, 
    \[
    \sup_{\sigma \in \langle M \rangle^\Nat }\Expect_{x_0}^\sigma[\tau_{\mathcal{B}_{r_\text{target}}}] ~\leq~ 
    \frac{1}{\varepsilon r_\text{target}^2}
    \max_{s \in S}
    x_0^{\top} Q_s x_0. 
    \]
\end{proposition}

\begin{proof}
We show that 
    \[ 
    \left\{ V_s(x) := x^{\top} Q_s x \mid s \in S \right\} 
    \] 
is an admissible path-complete ranking supermartingale for the target region $\mathcal{B}_{r_\text{target}}$ and the graph $\mathcal{G} = (S, E)$, namely, that it satisfies \[\forall (s, m, d) \in E \mathpunct.~     \forall x \in \Real^d \setminus \mathcal{B}_{r_\text{target}} \colon ~  P_m V_{d}(x) ~\leq~ V_{s}(x) - \varepsilon,
\]
for some $\varepsilon > 0$.

Firstly, we observe that since $Q_s \succeq 0$ in ~\cref{eqn:non-neg-quadratic}, $V_s$ is non-negative, for every $s \in S$.

Secondly, we show that for every $(s, m, d) \in E$,
\begin{align*}
    P_m[V_d](x) ~\leq~ V_s(x) - \varepsilon r_\text{target}^2
\end{align*}
for every $x \in \Real^d \setminus 
    \mathcal{B}_{r_\text{target}}$.
We note that for any $x \in \Real^d \setminus \mathcal{B}_{r_\text{target}}$:
\begin{align*}
    P_m[V_d](x) 
    &~=~ 
    \sum_{i = 1}^{K} p_{m,i} V_d(A_{m,i} x), \\
    &~=~ \sum_{i = 1}^{K} p_{m,i} ~x^{\top} A_{m,i}^{\top} Q_d A_{m,i} x.
\end{align*}
By \cref{eqn:ranking-sm-drift-condition}, we conclude
\begin{align*}
    P_m[V_d](x) & ~\leq~ 
    x^{\top}\left( Q_s - \varepsilon \mathbf{I}_{d \times d}\right) x, \\
    &~=~ V_s(x) - \varepsilon \lVert x \rVert_2^2 .
\end{align*}
Therefore,
\begin{align*}
    \forall x \in \Real^d \setminus \mathcal{B}_{r_\text{target}} \colon ~
    P_m[V_d](x) & ~\leq~ 
    V_s(x) - \varepsilon r_\text{target}^2.
\end{align*}

We next invoke Theorem 1 (with $\varepsilon r_\text{target}^2$ standing in for the $\varepsilon > 0$ required by the theorem) to conclude that 
\begin{align}
    {\sf E}_{x_0}^\sigma [ \tau_{\mathcal{B}_{r_\text{target}}}] & ~\leq~ \frac{1}{\varepsilon r_\text{target}^2} \max_{s \in S} V_s(x_0), \nonumber \\
    & ~=~ 
    \frac{1}{\varepsilon r_\text{target}^2} 
    \max_{s \in S} 
    x_0^{\top} Q_s x_0,\label{eqn:UB-ett-init}
\end{align}
for every $\sigma : \Nat \to \langle M \rangle$. By \cref{eqn:UB-ett-init} and the fact that the upper bound is independent of $\sigma$, we derive
\begin{align*}
    \sup_{\sigma \in \langle M \rangle^\Nat}
    {\sf E}_{x_0}^\sigma[\tau_{\mathcal{B}_{r_\text{target}}}] ~\leq~ 
    \frac{1}{\varepsilon r_\text{target}^2}
    \max_{s \in S}
    x_0^{\top} Q_s x_0,
\end{align*}
which concludes the proof.
\end{proof}

\subsection{Appendix~C: Detailed Proof of \cref{thm:graph-reach-avoid-sound}}
\label{app:pf-rasm}

We provide a proof that closely follows the argument of \cite[Theorem 2]{DBLP:conf/nips/ZikelicLVCH23}, reusing the part of the proof that applies to general measurable supermartingale functions without requiring Lipschitz continuity.

\setcounter{theorem}{1}
\begin{theorem} \label{thm:graph-reach-avoid-sound}
Let $(X, \Sigma)$ be a measurable state space, $T \in \Sigma$ a target region, $U \in \Sigma$ an unsafe region, and let $\{ P_m : m \in \langle M \rangle \}$ denote a switching stochastic system with initial state $x_0 \in X$. Suppose $\mathcal{G} = (S, E)$ is a path-complete graph over $\langle M \rangle$, and $\{ V_s : s \in S \}$ is a finite set of non-negative measurable functions $V_s : X \to \Real_{\geq  0}$, such that for every $s\in S$, every $x\in X$, and every $(s,m,t)\in E$, the following hold:
\begin{subequations}
\begin{align}
V_s(x_0) &\le 1, \label{eqn:rasm-init}\\
x\in U &\implies V_s(x) > 
\lambda,\label{eqn:rasm-unsafe}\\
x\notin T &\implies V_s(x)\ge\delta, \label{eqn:rasm-lowerbound}\\
x\notin T \text{ and } V_s(x)\le\lambda
&\implies P_m[V_t](x)\le\gamma V_s(x),\label{eqn:rasm-drift-edge}
\end{align}
\end{subequations}

\noindent for some $\lambda, \delta > 0$ and $\gamma \in (0, 1)$. Then
    \[
    \inf_{\sigma \in \langle M \rangle^\Nat }\Prob^\sigma_{ x_0 }\left[
    {\sf RA}(T, U)
    \right]
    ~\geq~ 1 - \frac{1}{\lambda}\gamma^{N},
    \]
where $N$ is an almost-sure lower bound upon the number of steps needed to exit the set $\{ x \in X \mid \max_{s \in S} V_s(x) \leq \lambda \}$ from the initial state $x_0$ under any switching signal $\sigma$.
\end{theorem}
\begin{proof}
Let $\sigma \in \langle M \rangle^\Nat$ be an arbitrary switching sequence. By the path-completeness of $\mathcal{G}$, together with the finiteness of $S$ and K{\"o}nig's Lemma \cite[Theorem 3.2]{harris2008combinatorics} there exists an infinite path $(s_0, s_1, \ldots, s_n, \ldots) \in S^\Nat$ for which 
$(s_i, \sigma_i, s_{i+1}) \in E$ for every $i \in \Nat$. 

Define the process
\begin{equation}\label{eqn:z-n-defn}
    Z_n(\omega) ~=~ V_{s_n}(\Phi_n(\omega)).
\end{equation}
We note that the process $Z_n$ satisfies 
\[
\Expect_{\delta_{x_0}}^\sigma[Z_0] \leq 1,
\]
owing to \cref{eqn:rasm-init}.
Furthermore, owing to \cref{eqn:rasm-lowerbound,eqn:rasm-unsafe}, $Z_n$ satisfies the following conditions $\Prob_{\delta_{x_0}}^\sigma$-almost surely for every $n \in \Nat$:
\begin{align}
    \Phi_n \in U &\implies Z_n > \lambda, \nonumber\\
    \Phi_n \notin T &\implies Z_n \geq \delta. \nonumber
\end{align}
Next, we show that 
\begin{align}\label{eqn:notinT-zleqlam-gamma-decr}
    \Phi_n \notin T \land Z_n \leq \lambda &\implies 
    \Expect_{\delta_{x_0}}^\sigma[
    Z_{n+1} \mid \mathcal{F}_n
    ] \leq \gamma Z_n
\end{align}
holds $\Prob_{\delta_{x_0}}^\sigma$-almost surely for every $n \in \Nat$. To this end, suppose $\Phi_n \notin T$ and $Z_n \leq \lambda$, meaning that $V_{s_n}(\Phi_n) \leq \lambda$. Invoking 
\cref{eqn:rasm-drift-edge} for the state $\Phi_n \in X$ and the edge $(s_{n}, \sigma_n, s_{n+1}) \in E$, we obtain that 
\begin{align}\label{eqn:drift-random-variable}
    P_{\sigma_n}[V_{s_{n+1}}](\Phi_n) ~\leq~ \gamma V_{s_n}(\Phi_n).
\end{align}
holds $\Prob_{\delta_{x_0}}^\sigma$ almost-surely. By Equation 1 in the main paper, \cref{eqn:drift-random-variable} implies 
\[
    \Expect_{\delta_{x_0}}^\sigma 
    ( V_{s_{n+1}}(\Phi_{n+1}) \mid \mathcal{F}_n )
    ~\leq~ \gamma V_{s_n}(\Phi_n)
\]
holds $\Prob_{\delta_{x_0}}^\sigma$ almost-surely, which establishes \cref{eqn:notinT-zleqlam-gamma-decr}.

Let us define the following stopping times:
\begin{itemize}
    \item the first hitting time of the target $\tau_T = \inf\{ n \in \Nat \colon \Phi_{n} \in T \}$,
    \item the first time at which $Z_n$ exceeds $\lambda$, namely $\tau_{\lambda} = \inf \{ n 
\in \Nat \mid Z_n > \lambda \}$
    \item the stopping time $\tau$, which is the minimum of the two stopping times just defined $\tau = \tau_T \land \tau_{\lambda}$.
\end{itemize}

Next, we observe that 
\begin{align}
    Z_n > \lambda & \overset{\eqref{eqn:z-n-defn}}{\implies}  V_{s_n}(\Phi_n) > \lambda 
    \nonumber \\
    &\implies 
    \max_{s \in S} V_s(\Phi_n) > \lambda \nonumber \\
    &\iff \Phi_n \notin \{ x \in X \mid \max_{s \in S} V_s(x) \leq \lambda \},
    \label{eqn:zn-ulam}
\end{align}
and that
\begin{align}
    \Phi_n \in U & \overset{\eqref{eqn:rasm-unsafe}}{\implies} \forall s \in S \mathpunct. V_s(\Phi_n) > \lambda \nonumber \\
    & \overset{\eqref{eqn:z-n-defn}}{\implies} Z_n > \lambda .
    \label{eqn:zn-ge-lam-when-in-U}
\end{align}
From \cref{eqn:zn-ulam,eqn:zn-ge-lam-when-in-U} and the definition of $N$, we conclude
\[
    \Prob_{\delta_{x_0}}^\sigma( 
    N \leq \tau_\lambda \leq \tau_U) ~=~ 1.
\]

Next, we define the stochastic process $Y_n$ as:
\[
    Y_n ~:=~ \gamma^{-(n\wedge \tau)} Z_{n \wedge \tau}, 
\]
and we prove that this is a non-negative supermartingale, that is, it is (i) non-negative, (ii) adapted, (iii) integrable, and (iv) satisfies the supermartingale property:
\begin{enumerate}[label=(\roman*)]
    \item Non-negativity of $Y_n$ follows by non-negativity of $Z_n$ and $\gamma$.
    \item Adaptedness of $Y_n$ follows from adaptedness of $Z_n$ and the fact that $\tau$ is a stopping time.
    \item Integrability holds for $Y_n$ because
    \[
        \Expect_{\delta_{x_0}} ^\sigma \left[ |Y_0| \right] ~\leq~ 1 
    \]
    and by the supermartingale property \cref{eqn:sm-property-yn} established by (iv), we conclude that 
    \[
    \Expect_{\delta_{x_0}}^\sigma[Y_{n + 1}] ~\leq~ \Expect_{\delta_{x_0}}
    ^\sigma[Y_{n}]
    \]
    from which integrability of $Y_n$ follows by induction. 

    \item To show that $Y_n$ satisfies the supermartingale property we must prove that
    \begin{equation}\label{eqn:sm-property-yn}
        \Expect^\sigma_{\delta_{x_0}}[Y_{n+1} \mid \mathcal{F}_n] ~\leq~ Y_n
    \end{equation}
    holds $\Prob_{\delta_{x_0}}^\sigma$-almost surely for all $n \in \Nat$.
    We first note that the conditional expectation in question is well-defined owing to the non-negativity of $Y_n$ \cite[Lemma B.3.1]{douc2018markov}. We substitute the pointwise equality 
    \begin{equation}\label{eqn:pointwise-ind}
        \mathbf{1}\{ \tau > n \}
        + \mathbf{1}\{ \tau \leq n
        \} ~=~ 1
    \end{equation}
    to decompose the conditional expectation of $Y_{n+1}$ given $\mathcal{F}_n$ into two terms:
        \begin{align}
    &\Expect^\sigma_{\delta_{x_0}}[
    Y_{n+1} \mid \mathcal{F}_n
    ] \nonumber \\
    &=~
    \Expect^\sigma_{\delta_{x_0}}[
    Y_{n+1}
    \mathbf{1} \{ \tau > n \}
    +
    Y_{n + 1}
    \mathbf{1} \{ \tau \leq n\}
    \mid \mathcal{F}_n
    ] \nonumber \\
    &=~
    \Expect^\sigma_{\delta_{x_0}}[
    Y_{n+1}
    \mathbf{1} \{ \tau > n \}
    \mid \mathcal{F}_n
    ]\label{eqn:two-terms-tau-cmp-n}\\
    &\qquad +
    \Expect^\sigma_{\delta_{x_0}}[
    Y_{n + 1}
    \mathbf{1} \{ \tau \leq n\}
    \mid \mathcal{F}_n
    ]
    \nonumber
    \end{align}
    We next use the definition of $Y_n$ and properties of the  conditional expectation operator to express each of the two terms in \cref{eqn:two-terms-tau-cmp-n} in terms of the conditional expectation of $Z_{n+1}$ given $\mathcal{F}_n$:
    \begin{itemize}
        \item For the first summand in \cref{eqn:two-terms-tau-cmp-n}, we prove that 
    \begin{equation}\label{eqn:simplify-1st-term}
    \Expect^\sigma_{\delta_{x_0}}[
    Y_{n+1}
    \mathbf{1} \{ \tau > n \} \mid \mathcal{F}_n ] ~\leq~ \mathbf{1} \{ \tau > n \} Y_n
    \end{equation}
    holds $\Prob^\sigma_{\delta_{x_0}}$-almost surely.
    On the event $\{\tau > n\}$, we have $\tau \geq n+1$, so $(n+1) \wedge \tau = n+1$ and therefore
    \[
        Y_{n+1}\, \ind{\tau > n} ~=~ \gamma^{-(n+1)} Z_{n+1}\, \ind{\tau > n}
    \]
    holds pointwise. Since $\tau$ is a stopping time, $\{\tau > n\} = \Omega \setminus \{\tau \leq n\} \in \mathcal{F}_n$. So $\ind{\tau > n}$ is a bounded $\mathcal{F}_n$-measurable random variable, and it can be taken out of the conditional expectation, together with the constant $\gamma^{-(n+1)}$:
    \begin{align}\label{eqn:1st-term-in-Z}
    &\Expect^\sigma_{\delta_{x_0}}[
    Y_{n+1}\, \ind{\tau > n}
    \mid \mathcal{F}_n
    ] \\
    &\qquad = 
    \ind{\tau > n}\,
    \gamma^{-(n+1)} 
    \Expect_{\delta_{x_0}}^\sigma 
    [Z_{n + 1} \mid \mathcal{F}_n]. \nonumber
    \end{align}
    Next, on the event $\{\tau > n\}$ we have $\tau_T > n$ and $\tau_{\lambda} > n$, so $\Phi_n \notin T$ and $Z_n \leq \lambda$, which implies $\Phi_n \notin U$.
    Both hypotheses of \cref{eqn:notinT-zleqlam-gamma-decr} therefore hold on $\{\tau > n\}$, and so
    \[
        \ind{\tau > n}\, \Expect_{\delta_{x_0}}^\sigma[Z_{n+1} \mid \mathcal{F}_n] ~\leq~ \ind{\tau > n}\, \gamma Z_n
    \]
    holds $\Prob^\sigma_{\delta_{x_0}}$-almost surely. Substituting this into \cref{eqn:1st-term-in-Z}, and using that $n \wedge \tau = n$ on $\{\tau > n\}$, we obtain
    \begin{align*}
    \Expect^\sigma_{\delta_{x_0}}[
    Y_{n+1}\, \ind{\tau > n}
    \mid \mathcal{F}_n
    ]
    &~\leq~ \ind{\tau > n}\, \gamma^{-(n+1)} \gamma Z_n \\
    &~=~ \ind{\tau > n}\, \gamma^{-n} Z_n \\
    &~=~ \ind{\tau > n}\, Y_n,
    \end{align*}
    which establishes \cref{eqn:simplify-1st-term}.

    \item For the second summand in \cref{eqn:two-terms-tau-cmp-n}, we prove that 
    \begin{equation}\label{eqn:simplify-2nd-term}
    \Expect^\sigma_{\delta_{x_0}}[ Y_{n+1} \mathbf{1} \{ \tau \leq n \} \mid \mathcal{F}_n ]
    ~=~ \mathbf{1} \{ \tau \leq n \} Y_n
    \end{equation}
    holds $\Prob^\sigma_{\delta_{x_0}}$-almost surely.

    On the event $\{\tau \leq n\}$ we have $(n+1) \wedge \tau = \tau = n \wedge \tau$, and therefore
    \[
        Y_{n+1}\, \ind{\tau \leq n} ~=~ \gamma^{-\tau} Z_{\tau}\, \ind{\tau \leq n} ~=~ Y_n\, \ind{\tau \leq n}
    \]
    holds pointwise. Since $\tau$ is a stopping time, $\{\tau \leq n\} \in \mathcal{F}_n$, and since $Y_n$ is $\mathcal{F}_n$-measurable by~(ii), the product $Y_n\, \ind{\tau \leq n}$ is $\mathcal{F}_n$-measurable. It is therefore left unchanged by the conditional expectation given $\mathcal{F}_n$, which yields \cref{eqn:simplify-2nd-term}.
    \end{itemize}

    Substituting \cref{eqn:simplify-1st-term,eqn:simplify-2nd-term} into \cref{eqn:two-terms-tau-cmp-n} and applying \cref{eqn:pointwise-ind} we obtain the desired \cref{eqn:sm-property-yn}.

\end{enumerate}

Together, the results (i)--(iv) show that the process $(Y_n)_{n \in \Nat}$ is a non-negative supermartingale.

We now use the non-negative supermartingale $Y_n$ to prove that:
\begin{equation}\label{eqn:tau-fin-as}
    \Prob_{\delta_{x_0}}^\sigma( \tau < \infty ) ~=~ 1.
\end{equation}
First, we note that $\tau = \infty$ if and only if both $\tau_{\lambda}= \infty$ and $\tau_T = \infty$.
We note that the following implications hold $\Prob_{\delta_{x_0}}^\sigma$-almost surely for every $n \in \Nat$:
\begin{align}
    \tau = \infty &\implies Y_n = \gamma^{-n} Z_n\label{eqn:y-n-inf},\\
    \tau = \infty &\implies 
    Z_n \geq \delta, \label{eqn:delta-z-lower}
\end{align}
where \cref{eqn:y-n-inf} holds since $n \land \infty = n$, and \cref{eqn:delta-z-lower} holds because $\tau = \infty$ implies that $\Phi_n \notin T$, and \cref{eqn:rasm-lowerbound} applies. Combining \cref{eqn:y-n-inf,eqn:delta-z-lower}, we conclude that 
\[
    \tau = \infty \implies Y_n ~\geq~ \delta \gamma^{-n}
\] 
holds $\Prob_{\delta_{x_0}}^\sigma$-a.s, for every $n \in \Nat$, and since $\gamma \in (0,1)$, this implies:
\begin{equation}\label{eqn:tau-inf-y-div}
    \tau = \infty \implies \lim_{n \to \infty }Y_n = \infty.
\end{equation}
Invoking the supermartingale convergence theorem \cite[Theorem 5.2.9]{Durrett2010} there must exist an integrable random variable $Y_\infty$ for which 
\begin{equation}\label{eqn:as-convergence-y-proc}
    \Prob_{\delta_{x_0}}^\sigma
    \left( 
    \lim_{n \to \infty} 
    Y_n = Y_\infty
    \right) ~=~ 1.
\end{equation}
This, together with \cref{eqn:tau-inf-y-div}, implies that $\Prob_{\delta_{x_0}}^\sigma(\tau = \infty) = 0$, which completes the proof of \cref{eqn:tau-fin-as}.

We now use $Y_n$ to upper-bound the probability of the event
$\Omega \setminus {\sf RA}(T, U)$ that the reach-avoidance specification is
violated. Since ${\sf RA}(T, U) = \{ \tau_T < \tau_U \}$ (note that
$\tau_T < \tau_U$ forces $\tau_T < \infty$), we have
\begin{equation}\label{eqn:ra-complement}
    \Omega \setminus {\sf RA}(T, U) ~=~ \{ \tau_U \leq \tau_T \}.
\end{equation}
Recall that $\tau_\lambda \leq \tau_U$ holds $\Prob_{\delta_{x_0}}^\sigma$-almost surely. Hence, on the event $\{ \tau_U \leq \tau_T \}$, we have $\tau_\lambda \leq \tau_U \leq \tau_T$, and therefore
\begin{equation}\label{eqn:tau-eq-taulam}
    \tau_U \leq \tau_T \implies \tau = (\tau_T \wedge \tau_\lambda) = \tau_\lambda
\end{equation}
holds $\Prob_{\delta_{x_0}}^\sigma$-almost surely.

Now consider the event $\{ \tau_U \leq \tau_T \} \cap \{ \tau < \infty \}$. By \cref{eqn:tau-eq-taulam}, on this event $\tau = \tau_\lambda < \infty$. Since $\tau_\lambda$ is the first time at which $Z_n$ exceeds $\lambda$, we have $Z_{\tau} = Z_{\tau_\lambda} > \lambda$. Moreover, $\tau = \tau_\lambda \geq N$ almost surely, and since $\gamma \in (0, 1)$, this gives $\gamma^{-\tau} \geq \gamma^{-N}$. Combining these two facts,
\[
    Y_\tau ~=~ \gamma^{-\tau} Z_\tau ~\geq~ \gamma^{-N} Z_{\tau_\lambda} ~>~ \lambda \gamma^{-N}.
\]
Since $\tau$ takes values in $\Nat$, we have $\sup_{n \in \Nat} Y_n \geq Y_\tau$, and we conclude that
\begin{align}\label{eqn:fail-implies-sup}
    \{ \tau_U \leq \tau_T \} \cap \{ \tau < \infty \}
    ~\subseteq~
    \Big\{ \sup_{n \in \Nat} Y_n \geq \lambda \gamma^{-N} \Big\}
\end{align}
holds $\Prob_{\delta_{x_0}}^\sigma$-almost surely.

Finally, since $(Y_n)_{n \in \Nat}$ is a non-negative supermartingale with $\Expect_{\delta_{x_0}}^\sigma[Y_0] = V_{s_0}(x_0) \leq 1$, the maximal inequality for non-negative supermartingales \cite[Corollary 4.4.7]{douc2018markov} yields
\begin{align}\label{eqn:maximal-ineq}
    \Prob_{\delta_{x_0}}^\sigma
    \Big( \sup_{n \in \Nat} Y_n \geq \lambda \gamma^{-N} \Big)
    ~\leq~ \frac{\Expect_{\delta_{x_0}}^\sigma[Y_0]}{\lambda \gamma^{-N}}
    ~\leq~ \frac{1}{\lambda} \gamma^{N}.
\end{align}
Combining \cref{eqn:ra-complement,eqn:fail-implies-sup,eqn:maximal-ineq}
with \cref{eqn:tau-fin-as}, we obtain
\begin{align}
    \Prob_{\delta_{x_0}}^\sigma\big( \Omega \setminus {\sf RA}(T, U) \big)
    &\leq
    \Prob_{\delta_{x_0}}^\sigma( \tau = \infty )
    \nonumber 
    \\
    &\qquad+
    \Prob_{\delta_{x_0}}^\sigma
    \Big( \sup_{n \in \Nat} Y_n \geq \lambda \gamma^{-N} \Big) \nonumber \\
    &\leq 0 + \frac{1}{\lambda} \gamma^{N}, \nonumber
\end{align}
that is,
\[
    \Prob_{\delta_{x_0}}^\sigma \big( {\sf RA}(T, U) \big)
    ~\geq~ 1 - \frac{1}{\lambda} \gamma^{N}.
\]
Since the switching signal $\sigma \in \langle M \rangle^\Nat$ was arbitrary,
and neither $\lambda$, $\gamma$ nor $N$ depends on $\sigma$, taking the
infimum over $\sigma$ completes the proof.
\end{proof}

\subsection{Appendix~D: Detailed Proof of Proposition~3}
\label{ssec:app-prop-3}

\setcounter{proposition}{2}
\begin{proposition} \label{Thm:ReachAvoidQuad}
Let $(S, E)$ be a path-complete graph, $x_0 \in \Real^d$ an initial state, and $r_\text{target} < r_\text{safe}$ be positive real numbers. 
Let there be $M$ switching modes, where for a given switching mode $1 \leq m \leq M$ we have a probability kernel $P_m$ which defines a distribution over a set of $K$ matrices:
\[
    P_m := \{ (A_{m, 1}, p_{m, 1}), \ldots, (A_{m,K}, p_{m,K}) \}.
\]
Suppose that, for some $\lambda > 0$ and $\gamma \in (0, 1)$, we have that for every
$s\in S$ and every $(s,m,t)\in E$,
\begin{subequations}\label{eq:main-rasm}
\begin{gather}
Q_s \succeq 0,\label{eqn:rasm-lmi-nonneg}\\
x_0^{\sf T}Q_sx_0\le1,
\label{eqn:rasm-lmi-init}
\\
r_\text{safe}^2 Q_s - \lambda \mathbf{I}_{d \times d} \succeq 0,
\label{eqn:lmi-for-safety-condition}
\\
\sum_{i=1}^{K}
p_{m,i}
A_{m,i}^{\sf T}
Q_t
A_{m,i}
\preceq \gamma Q_s.
\label{eqn:main-rasm-constraint}
\end{gather}
\end{subequations}

\noindent Then, 
    \[
    \inf_{\sigma \in \langle M \rangle^\Nat}
    \Prob_{x_0}^\sigma \left( 
    {\sf RA}(
    \mathcal{B}_{r_\text{target}},
    \Real^d \setminus \mathcal{B}_{r_\text{safe}}
    )
    \right)
    ~\geq~ 1 - \frac{1}{\lambda} \gamma^{N},
    \]
where $N$ is an almost-sure lower bound upon the number of steps needed to exit the set $
\{ 
x \in \Real^d \mid \max_{s \in S} x^{\sf T} Q_s x \leq \lambda
\}$
from the initial state $x_0$ under any switching signal $\sigma$.
\end{proposition}

\begin{proof}
We show that the collection of functions defined by 
\begin{align}\label{eqn:quad-template-lmi-rasm}
    \left\{ V_s(x) := x^{\top} Q_s x \mid s \in S \right\} 
\end{align} 
defines an admissible reach-avoid certificate satisfying the conditions of Theorem~2.

Firstly, we use the fact that $Q_s \succeq 0$ in~\Cref{eqn:rasm-lmi-nonneg} to confirm that each function $V_s$ is non-negative.

We next check each of the conditions required by Theorem~2 in turn:
\begin{itemize}
    \item We have that
    $V_s(x_0) ~=~ x_0^{\top} Q_s x_0 \leq 1$
    for every $s \in S$
    by \cref{eqn:rasm-lmi-init}. \\[-0.2cm]

\item We prove that 
\begin{equation}\label{eqn:containment-abstract}
    \forall s \in S \mathpunct,
    \forall x \in X \colon ~ 
    x \in U \implies V_s(x) > \lambda.
\end{equation}
Since $U = \Real^d \setminus \mathcal{B}_{r_\text{safe}}$, this requires us to prove
\[
    \forall s \in S \mathpunct, 
    \forall x \in X \colon~ 
    x \notin \mathcal{B}_{r_\text{safe}} \implies V_s(x) > \lambda,
\]
or equivalently:
\[
    \forall s \in S \mathpunct, 
    \forall x \in X \colon~ 
    V_s(x) \leq \lambda 
    \implies 
    x \in \mathcal{B}_{r_\text{safe}}.
\]
Expanding, this is equivalent to:
\begin{equation}\label{eqn:implication-unsafe-lambda}
    \begin{aligned}
    \forall s \in S,\ \forall x \in X: ~
    x^{\top} Q_s x \le \lambda \\
    \implies\;
    x^{\top}\mathbf{I}_{d \times d}x \le r_{\text{safe}}^2.
\end{aligned}
\end{equation}

Since $\lambda > 0$, the zero vector satisfies $x^{\top} Q_s x - \lambda < 0$ strictly, so we may apply a classic result about ellipsoid inclusions \cite[Appendix B.2, p.655]{Boyd2009} to conclude that
\cref{eqn:implication-unsafe-lambda} is equivalent to 
\begin{equation}\label{eqn:result-Sproc}
\setlength{\arraycolsep}{2pt}
\forall s \in S \mathpunct,
\exists \tau \geq 0 \colon 
\begin{bmatrix}
    \mathbf{I}_{d\times d} & 0\\
    0 & -r_\text{safe}^2
\end{bmatrix}
\preceq \tau 
\begin{bmatrix}
    Q_s & 0 \\
    0 & -\lambda
\end{bmatrix}.
\end{equation}

The diagonal system of \Cref{eqn:result-Sproc} is equivalent \cite[p.7]{LMI94} to
\[
    \forall s \in S \mathpunct, 
    \exists \tau \geq 0 \colon~
    \left( \mathbf{I}_{d \times d} ~\preceq~ \tau Q_s \right) ~\land~ \left( r_\text{safe}^2 ~\geq~  \lambda\tau \right) ,
\]
which is equivalent to
\begin{equation}\label{eqn:single-lmi}
    \forall s \in S \mathpunct,
    \exists \tau \in \left[ 
    0, \frac{r_\text{safe}^2}{\lambda}
    \right] \colon~
    \mathbf{I}_{d \times d} ~\preceq~ \tau Q_s .
\end{equation}

Moreover, \Cref{eqn:single-lmi} is equivalent to
\begin{equation}\label{eqn:final-lmi-levelset-containment}
    \forall s \in S \colon~ 
    \mathbf{I}_{d \times d} ~\preceq~ \frac{r_\text{safe}^2}{\lambda} Q_s,
\end{equation}
since the latter implies the former by taking $ \tau := \frac{r_{\text{safe}}^2}{\lambda}$. Conversely, if \cref{eqn:single-lmi} holds for some $0 \leq \tau \leq \frac{r_\text{safe}^2}{\lambda}$, then using $Q_s \succeq 0$,
    \[ 
    \frac{r_\text{safe}^2}{\lambda}   Q_s ~\succeq~ \tau Q_s ~\succeq~ \mathbf{I}_{d \times d}
    \]
establishing~\cref{eqn:final-lmi-levelset-containment}. 

We have established that \cref{eqn:containment-abstract} is equivalent to \cref{eqn:final-lmi-levelset-containment} which in turn is equivalent to \cref{eqn:lmi-for-safety-condition}. This proves that the collection of functions defined by \cref{eqn:quad-template-lmi-rasm} satisfy the condition in~\cref{eqn:containment-abstract} demanded by the proof rule. \\[-0.2cm]

\item We prove that 
\begin{equation}\label{eqn:exists-delta}
    \forall s \in S \mathpunct,
    \forall x \in X \colon~ 
    x \notin T \implies V_s(x) \geq \delta.
\end{equation}
for some $\delta > 0$. 
By \cref{eqn:lmi-for-safety-condition}, we note that 
\[
    Q_s ~\succeq~ \frac{\lambda}{r_\text{safe}^2} \mathbf{I}_{d \times d},
\]
which implies that the smallest eigenvalue $\lambda_\text{min}(Q_s)$ of $Q_s$ satisfies $\lambda_\text{min}(Q_s) \geq \frac{\lambda}{r_\text{safe}^2}$, which is strictly positive.
From the fact that
\[
\forall s \in S \mathpunct. 
    \inf_{x \in \Real^d \colon \lVert x \rVert_2 > r_\text{target}}
    x^{\top} Q_s x 
    =  r_\text{target}^2 ~\lambda_{\text{min}}(Q_s)
\]
we conclude 
\[
    \forall s \in S \mathpunct. 
    \inf_{x \in \Real^d \colon \lVert x \rVert_2 > r_\text{target}} 
    V_s(x) \geq \lambda \cdot \left( 
\frac{r_\text{target}^2}{r_\text{safe}^2}\right) 
\]

Therefore we define:
\[
    \delta: = \lambda \cdot \left( 
    \frac{r_\text{target}^2}{r_\text{safe}^2}
    \right)> 0.
\]
Having thus defined $\delta > 0$, we observe that it satisfies~\cref{eqn:exists-delta}, as required. \\[-0.2cm]

\item We prove that for every $(s,m,t) \in E$ and every $x \in X
$:
\[
    \left( x \notin T ~\land~ V_s(x) \leq \lambda \right) \implies \left( P_m[V_t](x) \leq \gamma V_s(x) \right).
\]
Consider an arbitrary $(s, m, t) \in E$ and any $x \in \Real^d$, we have that
\begin{align*}
    P_m[V_t](x) & ~=~ 
    \sum_{i = 1}^{K} p_{m,i} V_t(A_{m,i} x), \\
    & ~=~ 
    x^{\top}
    \left(
    \sum_{i = 1}^{K}
    p_{m,i}
    A_{m,i}^{\top} Q_t
    A_{m,i} \right) x\\
    &~\overset{\eqref{eqn:main-rasm-constraint}}{\leq}~ x^{\top}(\gamma Q_s) x = \gamma V_s(x),
\end{align*}
which proves the claim.
\end{itemize}

\noindent Therefore the collection of functions \cref{eqn:quad-template-lmi-rasm} yield a reach-avoid supermartingale with respect to the target region $\mathcal{B}_{r_\text{target}}$ and unsafe region $\Real^d \setminus \mathcal{B}_{r_\text{safe}}$ and parameters $\lambda > 0, \gamma \in (0, 1), \delta > 0,$ and $N$. We invoke Theorem 2 to conclude
\[
    \inf_{\sigma \in \langle M \rangle^\Nat}
    \Prob_{x_0}^\sigma \left( 
    {\sf RA}(\mathcal{B}_{r_\text{target}}, 
    \Real^d \setminus \mathcal{B}_{r_\text{safe}})
    \right) \geq 1 - \frac{1}{\lambda}\gamma^N,
\]
which completes the proof.
\end{proof}